%% file: manuscript.tex
\documentclass[aps,physrev,reprint,twocolumn,notitlepage,superscriptaddress,longbibliography,nofootinbib]{revtex4-2}
\usepackage{amsmath,amssymb,graphicx}
\usepackage[hidelinks]{hyperref}
\DeclareRobustCommand{\appref}[1]{\hyperref[#1]{App.~\ref*{#1}}}
\makeatletter
\let\reset@defer@citation\def@NAT@last@yr
\renewcommand*\def@NAT@last@yr[1]{%
  \ifx\NAT@last@yr\relax
    \let\reset@cite@run\@ne
    \reset@defer@citation{#1}%
  \else
    \ifx\reset@cite@run\@ne
      \let\reset@cite@run\tw@
      \let\reset@cite@second\NAT@last@yr
      \reset@defer@citation{\@citea}%
      \edef\NAT@last@yr{%
        \unexpanded\expandafter{\reset@cite@second}%
        \unexpanded\expandafter{\NAT@last@yr}}%
    \else
      \reset@defer@citation{#1}%
    \fi
  \fi
}
\makeatother
\makeatletter\input{umsb.fd}\makeatother
\DeclareFontShape{U}{msb}{m}{n}{<-6> s*[0.5] msbm10 <6-9> s*[0.7] msbm10 <9-> msbm10}{}
\makeatletter\input{omlcmm.fd}\makeatother
\DeclareFontShape{OML}{cmm}{b}{it}{<5>cmmib7 <6><7><8><9>gen*cmmib <10><10.95><12><14.4><17.28><20.74><24.88>cmmib10}{}

\ifdefined\XeTeXversion
\IfFileExists{fonts/times.ttf}{
\DeclareFontFamily{TU}{apslocalroman}{}
\DeclareFontShape{TU}{apslocalroman}{m}{n}{<-> "[fonts/times.ttf]:mapping=tex-text"}{}
\DeclareFontShape{TU}{apslocalroman}{m}{it}{<-> "[fonts/timesi.ttf]:mapping=tex-text"}{}
\DeclareFontShape{TU}{apslocalroman}{b}{n}{<-> "[fonts/timesbd.ttf]:mapping=tex-text"}{}
\DeclareFontShape{TU}{apslocalroman}{b}{it}{<-> "[fonts/timesbi.ttf]:mapping=tex-text"}{}
\DeclareFontShape{TU}{apslocalroman}{bx}{n}{<->ssub * apslocalroman/b/n}{}
\DeclareFontShape{TU}{apslocalroman}{bx}{it}{<->ssub * apslocalroman/b/it}{}
\DeclareFontShape{TU}{apslocalroman}{m}{sl}{<->ssub * apslocalroman/m/it}{}
\DeclareFontShape{TU}{apslocalroman}{m}{sc}{<-> "[fonts/times.ttf]:mapping=tex-text"}{}

\DeclareFontSubstitution{TU}{apslocalroman}{m}{n}
}{}
\fi
\newtheorem{theorem}{Theorem}
\newtheorem{proposition}{Proposition}
\newcommand{\tr}{\operatorname{Tr}}
\newcommand{\dd}{\mathrm d}
\newcommand{\R}{\mathcal R}
\newcommand{\pos}[1]{\left[#1\right]_+}
\begin{document}
\title{Universal qubit reset through structured readout environments}
\author{He Wang}
\email{dr\_hewang19@163.com}
\affiliation{Information Engineering University, 62 Kexue Avenue, Zhengzhou, 450001, Henan, China}
\author{Haoran He}
\affiliation{Information Engineering University, 62 Kexue Avenue, Zhengzhou, 450001, Henan, China}
\author{Yangyang Fei}
\affiliation{Information Engineering University, 62 Kexue Avenue, Zhengzhou, 450001, Henan, China}
\author{Weilong Wang}
\affiliation{Information Engineering University, 62 Kexue Avenue, Zhengzhou, 450001, Henan, China}
\author{Fudong Liu}
\email{lwfydy@126.com}
\affiliation{Information Engineering University, 62 Kexue Avenue, Zhengzhou, 450001, Henan, China}
\begin{abstract}
A lossy readout port can reset a qubit by transferring its excitation to a continuum. On the timescale of the bath memory, the port spectrum constrains both the accuracy of the reset channel and the energy deposited in the bath. We use a continuous Gaussian process tensor to obtain the channel and the two-time response that determines heat from the same control history. The field variance limits how quickly population can leave the excited state. A finite pulse can populate low-frequency modes only up to a spectral cap. Higher-frequency modes must carry the rest, setting a lower bound on heat. At positive temperature, low-frequency weight also makes the channel more sensitive to temperature drift. Oscillator-chain bounds certify diamond reset errors below $10^{-4}$ for both direct and Purcell-filtered readout. The filtered design has a wider certified temperature range, and its estimated heat lies closer to the spectral floor. For qubits sharing a port, a collective field can leave a Bell state dark. We quantify the minimum symmetry-breaking action needed to transfer population out of that sector.
\end{abstract}
\maketitle
\section{Introduction}\label{sec:intro}
A lossy readout mode provides a path for removing an excitation from a superconducting qubit. Experiments open this path by tuning the qubit into resonance or driving a sideband \cite{reed,geerlings,magnard,mcEwen}. Tunable Purcell filters and couplers let the same circuitry serve different roles during readout and reset \cite{xiao2026,fixed2026}. Multimode filters and engineered dissipative bands extend this control to the frequencies at which the port accepts an excitation \cite{gu2026,wideband2025}. When the pulse duration approaches the bath correlation time, the field created during one part of the pulse can act back on the qubit during another. The full port spectrum then matters even for a single reset operation.

The effect of that memory depends on what reset must accomplish. An excited-state population measurement tracks the removal of one excitation. For a qubit in a register, the operation must also remove any correlation with a reference while preserving the reference marginal. The diamond distance to the ground-state replacement channel captures both requirements \cite{watrous,kretschmann}. A description of reset must therefore retain the response to the control history and its effect on arbitrary inputs.

Qubit--ancilla models relate reset time and fidelity to the prepared state and the available interaction \cite{basilewitsch}. In the transverse spin--boson model, bath memory and counterrotating interactions remain explicit \cite{leggett}, and suppressing polaron formation can accelerate reset \cite{ortegareset,ortegaenv}. We use a process tensor to describe how the bath responds to the sequence of controls \cite{chiribella,pollock,pollockmarkov,milz,white}. In the continuum formulation \cite{wassner,fuksa}, the Gaussian influence functional supplies the correlations between interaction times \cite{feynman,makri1,strathearn,jorgensen,shi}. Contracting the process with the controls gives the terminal channel. Adding two time-ordered probes gives the correlation that determines the energy transferred to the bath.

The two readouts make it possible to ask how a change in the port spectrum affects both reset accuracy and its resource cost. The field variance sets the transfer scale in the speed bound. How that variance is distributed across frequencies sets the heat floor and, through thermal occupation, the stability bound for a fixed waveform. We use these constraints to select direct and Purcell-filtered readout networks, then certify the resulting pulses in the continuous bath. For a shared port, feasibility depends also on which states the field can couple. A dark Bell sector turns this additional constraint into a lower bound on the symmetry-breaking action.

\section{Readout networks as continuous Gaussian processes}\label{sec:circuit}
We take the qubit as the system. The readout cavity, the optional Purcell filter, and the transmission line form the environment. We use the Hamiltonian
\begin{equation}
H(t)=-\frac{\hbar\omega_q(t)}2 Z+H_E+\frac{\hbar u(t)}2 X\otimes B,\qquad Z|0\rangle=|0\rangle .\label{eq:H}
\end{equation}
The field $B$ has units of angular frequency and reduces to $2g(a+a^\dagger)$ for an isolated readout mode. The transverse interaction retains both rotating and counterrotating terms. The envelope $u(t)$ modulates the coupling to a fixed port coordinate $B$ of the time-independent network $H_E$. Initially, the bath is in stationary, zero-mean Gaussian equilibrium, independent of the qubit and any reference. The coupling vanishes at both endpoints, $u(0)=u(T)=0$.

\begin{figure*}[t]
\includegraphics[width=0.91\textwidth]{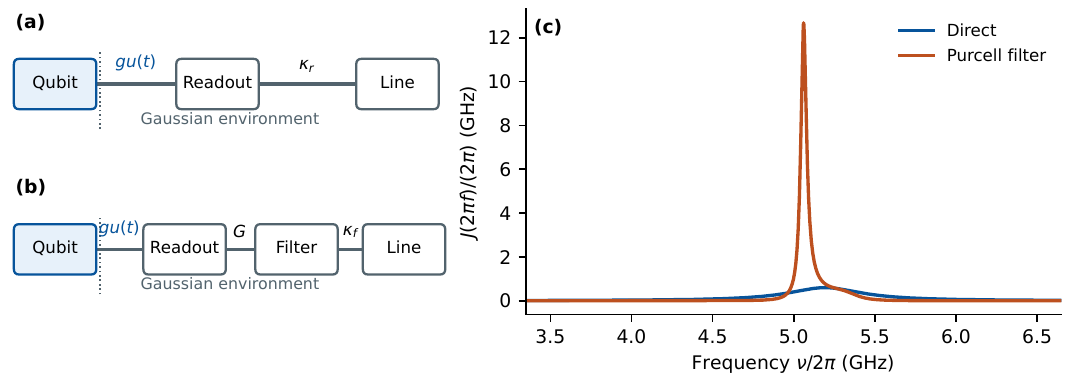}
\caption{Readout circuits and their local spectra. (a) The readout cavity decays directly into the transmission line. (b) A Purcell filter couples the cavity to the line. (c) Field spectral densities at the qubit port for the designs in Table~\ref{tab:main}. The two peaks of the filtered spectrum arise from hybridization of the cavity and filter modes.}\label{fig:spectrum}
\end{figure*}

Let $D_j(\nu)=\omega_j^2-\nu^2-i\kappa_j\nu$, $D_0(\nu)=\omega_r^2-\nu^2$, and $\lambda=2G\sqrt{\omega_r\omega_f}$. For the circuits in Fig.~\ref{fig:spectrum}, these give
\begin{equation}
\chi_{rr}^{\rm d}=D_r^{-1},\qquad \chi_{rr}^{\rm f}=\frac{D_f}{D_0D_f-\lambda^2} .\label{eq:suscept}
\end{equation}
For $\nu>0$, the local spectral density is $J(\nu)=(8g^2\omega_r/\pi)\operatorname{Im}\chi_{rr}(\nu)$. In this model, the filter shifts and reshapes the resonances and steepens the high-frequency decay from $\nu^{-3}$ to $\nu^{-7}$. See \appref{app:circuit} for the response derivation and normalization.

Standard circuit quantization supplies the qubit and oscillator description \cite{koch,nigg}. Filtered readout and tunable coupling provide the circuit elements used in the model \cite{reed,jeffrey,sete,heinsoo}.

The same local spectrum determines the time correlations of the field seen by the qubit. With $\beta=(k_B\vartheta)^{-1}$ and $n_\beta(\nu)=(e^{\beta\hbar\nu}-1)^{-1}$, the kernel is
\begin{equation}
C_\vartheta(t)=\int_0^\infty J(\nu)\left[(1+n_\beta)e^{-i\nu t}+n_\beta e^{i\nu t}\right]\dd\nu .\label{eq:thermal}
\end{equation}
In the $X$ basis a pair of system paths has sources $q_\pm(t)=u(t)x_\pm(t)/2$, with $x_\pm=\pm1$. Define $q_\Delta=q_+-q_-$ and $R_q(t,s)=C_\vartheta(t-s)q_+(s)-C_\vartheta(t-s)^*q_-(s)$. The Gaussian cumulant gives the logarithm of the influence functional,
\begin{equation}
\ln\mathcal F=-\int_0^T\dd t\int_0^t\dd s\,q_\Delta(t)R_q(t,s).\label{eq:if}
\end{equation}
For fixed $u$, the frequency waveform defines a continuous instrument on the spin--boson process \cite{wassner,fuksa}. Retaining the initial and final qubit legs gives the channel
\begin{equation}
\Phi_T=\mathcal T_u[\mathcal I_{\omega_q}].\label{eq:comb}
\end{equation}
The coupling envelope weights pairs of interaction times. The frequency waveform controls the phase between those times and thereby selects the part of the spectrum that participates in transfer. The resulting process retains correlations across control windows. For a chosen waveform, its open endpoints specify the channel to be optimized. Its two-time response, weighted by the physical energy spectrum, determines the bath heat (see \appref{app:comb} and \appref{app:heat-readout}).

\section{Reset as a channel control problem}\label{sec:control}
To turn Eq.~\eqref{eq:comb} into a control objective, define $P_0=|0\rangle\langle0|$, $\R_0(\rho)=P_0\tr\rho$, and $e=\|\Phi_T-\R_0\|_\diamond$ in the unhalved norm. Let $q=\|\Phi_T^\dagger(I-P_0)\|_\infty$ be the largest terminal excitation probability. We call the channel an $\epsilon$-reset if $e\le\epsilon$.
\begin{proposition}[Population and channel error]\label{prop:pop}
For any qubit channel,
\begin{equation}
2q\le e\le\min\{2,2\sqrt q+q\} .\label{eq:pop}
\end{equation}
If $\Phi_T(I/2)=P_0$, then $\Phi_T=\R_0$. If $\Phi_T(I/2)$ has excitation probability $\bar p$, then $q\le2\bar p$. For the parity-covariant dynamics of Eq.~\eqref{eq:H}, $q$ is the larger of the two basis-input excitation probabilities.
\end{proposition}
Measuring excitation on the output of an input attaining $q$ gives the lower bound. For the upper bound, project a joint qubit--reference output onto the qubit ground state. The gentle measurement bound contributes $2\sqrt q$, and the discarded part of the reference marginal has trace at most $q$. The trace $2\bar p$ of the positive operator $\Phi_T^\dagger(I-P_0)$ bounds its largest eigenvalue. For $\bar p=0$, the upper bound forces $e=0$.

The square-root term allows ground--excited coherence, which can remain at the scale of a residual excitation amplitude even when the population is small. Joint parity in Eq.~\eqref{eq:H} reduces the channel to two basis-input populations and two complex coherence-transfer coefficients. These six real coordinates determine the normalized Choi matrix and hence the channel error used in the search (see \appref{app:diamond-readout}).

We parameterize $u$ and $\omega_q$ by clamped degree-five splines and constrain their amplitudes and slopes. The pulses begin and end at the idle Hamiltonian. Alongside error and duration, we track the largest positive control work over input states,
\begin{equation}
W_+^{\rm worst}=\sup_\rho\int_0^T\pos{\tr[\rho_{SE}(t)\dot H(t)]}\dd t\label{eq:work}
\end{equation}
where the instantaneous control power is $-\hbar\dot\omega_q\langle Z\rangle/2+\hbar\dot u\langle X\otimes B\rangle/2$. The second term is the work of opening and closing the coupling. Both observables are invariant under joint parity. The power therefore depends only on the initial qubit populations, and convexity of its positive part puts the maximum in Eq.~\eqref{eq:work} at a basis input.

To evaluate the terminal channel error over the spline coefficients, we represent the Gaussian kernel by a sum of exponentials. A finite auxiliary hierarchy turns those decaying memories into dynamical variables and gives a differentiable terminal readout \cite{tanimura89,tanimura20,ikeda}. The terminal adjoint carries the effect of early changes in the controls through these variables to the final error \cite{khaneja,fux,zhu}. See \appref{app:hierarchy} for the derivation. Before searching over waveforms, we can rule out some circuit settings directly from the field correlations.

\section{Finite-time resource bounds and network selection}\label{sec:resources}
\subsection{Coupling action and finite-time feasibility}
Write $A_j=\int_0^T|u|^j\dd t$ for $j=1,2$ and $K_C=\int_0^\infty|C_\vartheta(s)|\dd s$. The absolute correlation action is
\begin{equation}
A_C=\int_0^T\dd t\int_0^t\dd s\,|u(t)u(s)C_\vartheta(t-s)|.
\end{equation}
\begin{samepage}
\begin{theorem}[Time, precision, and coupling action]\label{thm:speed}
Under Eq.~\eqref{eq:H} with finite $C_\vartheta(0)$,
\begin{equation}
e\ge2\cos^2\left(\min\left\{\frac{\sqrt{C_\vartheta(0)}}2 A_1,\frac\pi2\right\}\right).\label{eq:speed}
\end{equation}
Set $\theta_\epsilon=\arccos\sqrt{\epsilon/2}$ for $0\le\epsilon<2$. Reset with $e\le\epsilon$ requires $A_1\ge 2\theta_\epsilon/\sqrt{C_\vartheta(0)}$. For a Gaussian bath it also requires
\begin{equation}
A_C\ge 2-\epsilon,\qquad
A_2\ge\max\!\left\{\frac{2-\epsilon}{K_C},\frac{4\theta_\epsilon^2}{TC_\vartheta(0)}\right\}.
\label{eq:action}
\end{equation}
\end{theorem}
\end{samepage}
Let $\psi_0(t)$ be the purified trajectory from $|1\rangle$ with the coupling turned off, and let $U$ be the full propagator. The generator of $U(t,0)^\dagger\psi_0(t)$ acts through the difference of the two Hamiltonians. Its norm on that vector is $|u(t)|\sqrt{C_\vartheta(0)}/2$. The integral of this speed bounds the Fubini--Study angle between the two final vectors \cite{anandan,deffner}. The uncoupled vector stays in the excited sector, so their squared overlap lower-bounds the excited population. Proposition~\ref{prop:pop} then gives Eq.~\eqref{eq:speed}.

For the action bound, keep $H_S(t)$ fixed and compare the physical kernel with the zero Gaussian kernel. Theorem~\ref{thm:stable} gives $\|\Phi_T-\Phi_0\|_\diamond\le A_C$ since $S=X/2$ and $d_H=0$. The uncoupled channel leaves the excited input unchanged, giving reset error $2$. The triangle inequality yields $A_C\ge 2-\epsilon$. Young's inequality gives $A_C\le K_C A_2$, while $A_1^2\le TA_2$ transfers the speed constraint to $A_2$.

The speed bound limits the angle the state can travel out of the excited sector using the instantaneous rms field. The $K_C$ branch also measures how long the field stays correlated. Rapid decay of $|C_\vartheta(t)|$ can leave too little accumulated action to reach the target, even when the equal-time variance is large.

With $|u|\le u_{\max}$ and $|\dot u|\le v$, integrating $b_T(t)=\min\{u_{\max},vt,v(T-t)\}$ bounds $A_1$, and integrating $b_T^2$ bounds $A_2$. If $|\ddot u|\le a_c$ and the endpoint slopes vanish, the envelope also includes $a_ct^2/2$ and $a_c(T-t)^2/2$ in the minimum. Nonnegative clamped controls must satisfy
\begin{equation*}
 \int_0^T |\ddot u|^2\dd t\ge\frac{2880\theta_\epsilon^2}{C_\vartheta(0)T^5}.
\end{equation*}
The $T^{-5}$ scaling follows from fixing both the values and slopes at the endpoints (see \appref{app:work-temp}). At fixed normalized spectrum, increasing $g$ enlarges the attainable set if the control class admits the rescaling $u\mapsto(g_{\rm old}/g_{\rm new})u$. This rescaling leaves the physical interaction invariant.

\subsection{Entropy balance, net work, and positive work}
Once the available interaction permits population transfer, reset still requires the bath to receive the entropy removed from a mixed input. For a Gibbs bath at positive temperature with finite heat and entropy balance \cite{landauer,reeb,perarnau,rolandi,taranto,vu},
\begin{equation}
\beta Q_\rho=S(\rho_S^i)-S(\rho_S^f)+I(S:E)_f+D(\rho_E^f\|\tau_E).\label{eq:entropy}
\end{equation}
Here $Q_\rho$ is the net heat absorbed by the bath and all entropies use natural logarithms. The last two terms account for joint correlations and displacement of the bath from equilibrium. For the maximally mixed input, an $\epsilon$-reset with $\delta=\epsilon/2\le1/2$ implies $Q_{\rm mix}\ge k_B\vartheta[\ln2-h_2(\delta)]$, where $h_2$ is the binary entropy. Because the coupling vanishes at the endpoints, $W_{\rm net}=\Delta E_S+Q_\rho$. For equal endpoint gaps $\Delta$, minimizing $\Delta(p-1/2)+k_B\vartheta[\ln2-h_2(p)]$ on $[0,\delta]$ gives the net-work lower bound. The minimizer is $\min\{\delta,(1+e^{\beta\Delta})^{-1}\}$.

For an excited input, the qubit can supply up to $\Delta$ of the heat through its initial energy. A necessary heat $Q_1^{\rm lb}(T,\epsilon)$ therefore gives $W_+^{\rm worst}/T\ge[Q_1^{\rm lb}(T,\epsilon)-\Delta]_+/T$. If an independently calibrated actuator requires $E_{\rm drive}\ge\kappa_{\rm act} A_2$, Eq.~\eqref{eq:action} also sets a lower bound on its average drive power.

\subsection{Spectral heat bounds at zero and positive temperature}
The entropy balance gives no positive heat floor from the entropy change of a pure excited input. The port spectrum gives a separate constraint by limiting how much occupation a pulse can place at low frequencies. Let $s=1-\epsilon/2$, $a=A_1^2/4$, and $I_{j,\beta}=\int_0^\infty\nu^jJ(\nu)n_\beta(\nu)\dd\nu$ for $j=0,1$. Define the cumulative occupation cap $\mathcal N(x)=a[I_{0,\beta}+\int_0^x J(\nu)(1+n_\beta)\dd\nu]$ and the maximum energy subtraction in frequency units, $\mathcal E_-=a I_{1,\beta}$.
\begin{theorem}[Spectral constraint on heat]\label{thm:heat}
Suppose Eq.~\eqref{eq:H} implements an $\epsilon$-reset, with finite thermal variance and first energy moment. Starting from the excited input, the net bath heat satisfies
\begin{equation}
Q_1/\hbar\ge\int_0^\infty\pos{s-\mathcal N(x)}\dd x-\mathcal E_- .\label{eq:heat}
\end{equation}
For $\vartheta=0$, $n_\beta=0$. Feasibility requires $s\le a\int_0^\infty J(1+2n_\beta)\dd\nu$.
\end{theorem}
In a thermal purification, two vacuum branches carry couplings $\sqrt{J(1+n_\beta)}$ and $\sqrt{Jn_\beta}$ \cite{araki,tamascelli19}. Their occupation measures satisfy $\dd\bar N_+\le aJ(1+n_\beta)\dd\nu$ and $\dd\bar N_-\le aJn_\beta\dd\nu$. Conservation of joint parity requires at least one branch excitation whenever an initially excited qubit ends in $|0\rangle$. The total mean occupation is therefore at least $s$. The heat equals the positive-branch energy minus the negative-branch energy. The lowest heat allowed by these caps is obtained by filling the negative branch to capacity and placing the remaining positive weight at the lowest frequencies that can accommodate it. Thus $[s-\mathcal N(x)]_+$ measures the occupation that must still lie above $x$. Integrating this deficit and including the thermal subtraction gives Eq.~\eqref{eq:heat}. See \appref{app:heat-floor} for the derivation of the caps and the refinement based on Parseval's identity.

\begin{figure*}[t]
\includegraphics[width=0.91\textwidth]{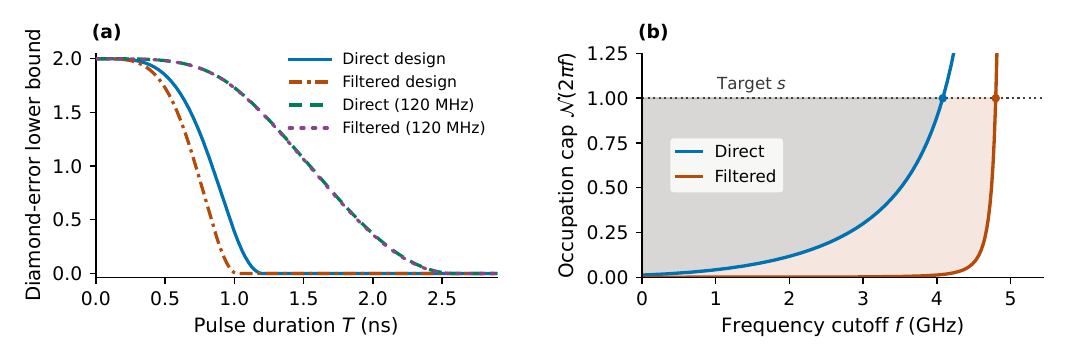}
\caption{Spectral constraints on reset. (a) Diamond-error floor from Eq.~\eqref{eq:speed} for the two designs in Table~\ref{tab:main} and their 120 MHz reference networks. Both 120 MHz references use a 5.00 GHz cavity. The cavity linewidth is 150 MHz in the direct network. The filtered network has a 5.05 GHz filter with a 300 MHz linewidth and 110 MHz cavity--filter coupling. The action is maximized under $0\le u\le1$ and $|\dot u|\le2\,\mathrm{ns}^{-1}$. (b) Cumulative occupation cap $\mathcal N(2\pi f)$ at maximal action for the two 120 MHz references at $T=10$ ns and 20 mK. The horizontal line is $s=1-\epsilon/2$ for $\epsilon=10^{-3}$. Each shaded area between the cap and the target, multiplied by $h$, gives the integral term of the heat bound in Eq.~\eqref{eq:heat}. The corresponding subtraction is $\hbar\mathcal E_-$.}\label{fig:resource}
\end{figure*}
For the maximally mixed input, let $C_{\rm mix}=\tfrac12\|\rho_{SE}^f-\rho_S^f\otimes\rho_E^f\|_1$ and $M_{1,+}=\int_0^\infty\nu J(\nu)(1+n_\beta)\dd\nu$. Pinsker's inequality and the positive-branch cap give
\begin{equation}
k_B\vartheta[\ln2-h_2(\delta)+2C_{\rm mix}^2]
\le Q_{\rm mix}\le \frac{\hbar}{4} M_{1,+} A_1^2 .\label{eq:combined}
\end{equation}
At a given accuracy, entropy removal and residual correlation set the minimum heat in Eq.~\eqref{eq:combined}. The spectral moment and available coupling action set the maximum heat the port can absorb within the pulse. Figure~\ref{fig:resource} separates two ways the spectrum constrains the design. In panel (a), an error floor above the target excludes a duration for every allowed waveform. Once the floor reaches zero, this speed bound ceases to exclude even the ideal target. In panel (b), the shaded height measures the occupation that modes below the indicated frequency cannot accommodate. The direct reference has more capacity below the readout band, so it reaches the target at about 4.08 GHz, compared with 4.80 GHz for the filtered reference. The larger area for the filtered reference corresponds to more of the excitation having to be placed at higher frequencies, which raises the heat floor after the thermal subtraction.

\section{Reset in two continuous readout environments}\label{sec:cert}
\begin{figure*}[t]
\includegraphics[width=0.91\textwidth]{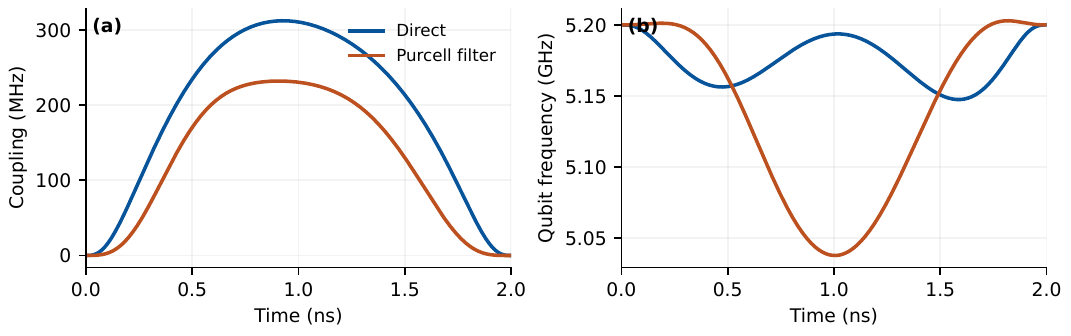}
\caption{Joint controls for the two readout designs. (a) Executed coupling $gu(t)/(2\pi)$. (b) Qubit frequency $f_q(t)$. Both pulses smoothly restore the idle Hamiltonian.}\label{fig:controls}
\end{figure*}

The speed floor in Fig.~\ref{fig:resource}(a) gives a starting point for selecting the networks. At 20 mK, it puts the 2 ns diamond error above $0.36$ in both 120 MHz reference networks, for every allowed frequency waveform. We raise the accessible coupling to increase the available action, then use linewidth and detuning to shape the transfer band. Figure~\ref{fig:spectrum} shows the resulting spectra, and Fig.~\ref{fig:controls} shows the controls that use them.

Table~\ref{tab:main} uses these designs as benchmarks for an effective two-level transition coupled to a structured continuum. In a weakly anharmonic transmon \cite{koch}, the executed coupling can approach the separation between neighboring transitions. A multilevel description then resolves how the pulse bandwidth, time-dependent detunings, and transition matrix elements sample the port spectrum and populate higher levels.

\begin{table*}[t]
\caption{Two-level readout benchmarks at $T=2$ ns and $\vartheta=20$ mK. Frequencies are given as ordinary frequencies. The controls obey $0\le u\le1$, $4.70\le f_q\le5.45$ GHz, $|\dot u|\le2\,\mathrm{ns}^{-1}$, and $|\dot f_q|\le1\,\mathrm{GHz/ns}$, with an idle frequency of 5.20 GHz. The oscillator-chain expansion certifies the diamond-error bounds for the continuous baths (see \appref{app:cert}). The excitation-probability bounds are half the diamond bounds. For the excited input, Eq.~\eqref{eq:heat} gives the spectral lower bound on $Q_1$, and the Gaussian auxiliary contraction of Eq.~\eqref{eq:cpt-heat} estimates $Q_1$. The positive-work and mean positive-power estimates are worst-case values over input states.}\label{tab:main}
\begin{ruledtabular}
\begin{tabular}{lcc}
 & Direct & Filtered \\
 Readout frequency (GHz) & 5.20 & 5.10 \\
 Filter frequency (GHz) & & 5.30 \\
 Linewidth (MHz) & 550 & 300 \\
 Cavity--filter coupling (MHz) & & 110 \\
 Qubit coupling scale (MHz) & 360 & 480 \\
 Peak qubit coupling (MHz) & 312 & 232 \\
 Coupling action $A_1$ (ns) & 1.06234 & 0.53775 \\
 Certified diamond-error upper bound & $9.761\times10^{-5}$ & $3.087\times10^{-5}$ \\
 Excitation-probability upper bound & $4.881\times10^{-5}$ & $1.544\times10^{-5}$ \\
 Spectral lower bound on $Q_1$ ($10^{-24}$ J) & 2.710 & 3.330 \\
 Estimated net bath heat $Q_1$ ($10^{-24}$ J) & 3.435 & 3.373 \\
 Positive work ($10^{-26}$ J) & 3.11 & 5.17 \\
 Mean positive power ($10^{-17}$ W) & 1.56 & 2.59 \\
\end{tabular}
\end{ruledtabular}
\end{table*}

We first search for candidate controls by minimizing the finite-$L$ objective
\begin{equation}
J_L(\boldsymbol\theta)=\left\|\Phi_T^{(L)}(\boldsymbol\theta)-\mathcal R_0\right\|_\diamond,
\label{eq:search-objective}
\end{equation}
over the joint spline coefficients $\boldsymbol\theta$. Here $\Phi^{(L)}$ is the terminal map of the fitted Gaussian kernel in an auxiliary hierarchy truncated at total tier $L$. The search uses $L=3$ to screen network and pulse candidates, then refines the selected candidates at $L=4$. At each network setting, sequential quadratic programming updates the two splines jointly under the amplitude, frequency, slew-rate, and endpoint constraints stated above (see \appref{app:controls} for the splines). The objective is the full, unhalved diamond distance. See \appref{app:hierarchy} for the parity-reduced contraction and its gradient. The adjoint propagates the terminal channel error back through the bath memory and into both controls.

Once the waveform is fixed, we bound its error in the continuous bath. We approximate the port spectrum by a positive discrete measure and map its modes to oscillator chains \cite{chin,woods,tamascelli18}. The change in the field correlation bounds the resulting channel shift. On each chain, the trajectory residual bounds the error in the terminal Choi matrix. The two coherence amplitudes share a single bound on their combined shift (see \appref{app:diamond-readout}). Together these estimates place both designs below $10^{-4}$ in diamond error (Table~\ref{tab:main}).

The frequency traces show where each waveform uses the local spectrum. When the coupling is strongest, the direct waveform stays close to the bare cavity frequency. Hybridization produces two peaks in the filtered spectrum [Fig.~\ref{fig:spectrum}(c)]. The filtered waveform sweeps toward the lower hybrid resonance during transfer, then returns to idle as the coupling closes [Fig.~\ref{fig:controls}(b)]. It reaches a tighter certified error bound at a lower peak coupling, with a higher positive-work cost.

These frequency trajectories also help interpret the net heat for an excited input. For each waveform, we evaluate Eq.~\eqref{eq:heat} using its $A_1$ and certified error bound. The two-time response in Eq.~\eqref{eq:cpt-heat} gives a numerical estimate of $Q_1$. The estimate lies about $27\%$ above the floor for direct readout and $1.3\%$ above it for filtered readout (Table~\ref{tab:main}). The broad direct spectrum leaves room in the occupation cap below the frequencies used for transfer. In the filtered spectrum, much of that capacity is concentrated in the hybrid resonances, so the floor is closer to the estimated heat. The weight below the transfer band also matters when the bath temperature changes.
\section{Stability of a fixed waveform}\label{sec:stability}
The same pulse can sample a different bath when the temperature drifts. Changes in device parameters can also alter the executed controls. Let $\xi$ denote the parameters that fix the qubit Hamiltonian $H_{S,\xi}$ and the weighted kernel $K_\xi(t,s)=u_\xi(t)u_\xi(s)C_\xi(t,s)$. Write $d_H=(2/\hbar)\int_0^T\|H_{S,\xi}(t)-H_{S,\xi_0}(t)\|_\infty\dd t$ for the integrated change in the qubit Hamiltonian. The change in the bath influence is
\begin{equation*}
d_K=4\|S\|_\infty^2\int_0^T\dd t\int_0^t\dd s\,|K_\xi(t,s)-K_{\xi_0}(t,s)|.
\end{equation*}
\begin{samepage}
\begin{theorem}[Physical kernel stability]\label{thm:stable}
In the bath interaction picture, let the coupling be $\hbar S\otimes F_\xi(t)$ with fixed bounded Hermitian $S$. Each field is centered and Gaussian in a bath state independent of the input and reference. Assume that both covariances $K_\xi(t,s)=\langle F_\xi(t)F_\xi(s)\rangle$ and $K_{\xi_0}$ are absolutely integrable on $\Delta_2=\{0<s<t<T\}$. Suppose the joint propagators exist and the reduced dynamics admit the Gaussian Wick expansion along the independent-bath interpolation below. Then
\begin{equation}
\|\Phi_\xi-\Phi_{\xi_0}\|_\diamond\le\min\{2,d_H+d_K\}.\label{eq:kernelbound}
\end{equation}
\end{theorem}
\end{samepage}
Duhamel's formula bounds the effect of changing $H_S$ by $d_H$. At fixed $H_S$, mix the controlled fields on independent baths:
\begin{equation*}
 F_\lambda(t)=\sqrt{1-\lambda}\,F_{\xi_0}(t)+\sqrt{\lambda}\,F_\xi(t),\quad 0\le\lambda\le1.
\end{equation*}
Independence and zero means give the covariance $(1-\lambda)K_{\xi_0}+\lambda K_\xi$. This construction includes the full time dependence of each coupling envelope. For the ports in Eq.~\eqref{eq:H}, $\int_{\Delta_2}|K|\,\dd s\dd t\le C_\vartheta(0)A_1^2/2$. On each of $N$ equal steps, the Wick expansion bounds the channel shift by $e^{d_K/N}-1$ \cite{mascherpa} (see \appref{app:chain-bridge}). Summing the steps and taking $N\to\infty$ gives $d_K$. The bound of two follows from channel normalization.

At fixed spectrum and executed controls, write $\vartheta_0=20$ mK and $\Delta n=n_\vartheta-n_{\vartheta_0}$. The effect of a temperature change is bounded by
\begin{equation}
|e(\vartheta)-e(\vartheta_0)|\le A_1^2\int_0^\infty J(\nu)|\Delta n(\nu)|\dd\nu.\label{eq:temp}
\end{equation}
The difference kernel is $2u(t)u(s)\int_0^\infty J(\nu)\Delta n(\nu)\cos[\nu(t-s)]\dd\nu$. Integrating $|u(t)u(s)|$ over the ordered triangle gives $A_1^2/2$, which cancels this factor of two. For joint parameter drift, the fixed command meets the target wherever the right-hand side of Eq.~\eqref{eq:kernelbound} fits within its nominal error margin.

\begin{figure*}[t]
\includegraphics[width=0.91\textwidth]{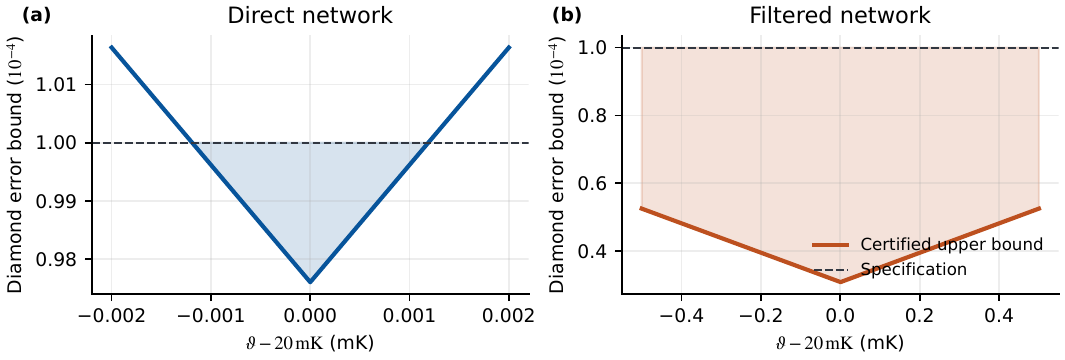}
\caption{Certified temperature dependence of the fixed pulses. Each curve adds the slope allowance from Eq.~\eqref{eq:temp} to the continuous-bath upper bound in Table~\ref{tab:main}. Shading marks the temperatures at which the upper envelope stays below $10^{-4}$, within the respective plotted range. The panels use different temperature scales.}\label{fig:stability}
\end{figure*}

A temperature change alters the Bose occupation most strongly at low frequencies. Its overlap with $J$, weighted by $A_1^2$, sets the slope bound in Eq.~\eqref{eq:temp}. The filtered design reduces this overlap and also uses a smaller coupling action. Over $[19.5,20.5]$ mK, the bounds on the error slope are $2.012\times10^{-3}\,\mathrm{mK}^{-1}$ for direct readout and $4.335\times10^{-5}\,\mathrm{mK}^{-1}$ for filtered readout (see \appref{app:work-temp}). In Fig.~\ref{fig:stability}, the slope sets how quickly the upper envelope rises away from the nominal temperature. The starting height sets the margin before that envelope crosses $10^{-4}$. Together these give certified intervals of approximately $[19.999,20.001]$ mK and $[19.5,20.5]$ mK, respectively, within the temperature ranges examined.

\section{Residual qubit--bath correlation}\label{sec:corr}
The error envelopes constrain the terminal qubit channel. At the same endpoint, where the coupling closes, the joint state can still retain correlations formed during the pulse. For input $\rho$ and the specified physical bath, define $C(\rho)=\frac12\|\rho_{SE}^f-\rho_S^f\otimes\rho_E^f\|_1$ and set $C_\star=\sup_\rho C(\rho)$.
\begin{theorem}[Correlation envelope]\label{thm:corr}
For any joint state with a qubit marginal, let $d=\det\rho_S$. Then $C(\rho)\le\sqrt d+d$, with equality for a pure joint state. An $\epsilon$-reset with $\epsilon\le1$ therefore obeys
\begin{equation}
C_\star\le\sqrt{(\epsilon/2)(1-\epsilon/2)}+(\epsilon/2)(1-\epsilon/2).\label{eq:corr}
\end{equation}
With a pure prepared bath, the joint evolution gives a Stinespring isometry. All such dilations of the same channel give the same $C(\rho)$ for each input.
\end{theorem}
To prove Theorem~\ref{thm:corr}, use the two Schmidt weights of a pure joint state $1-p,p$. Subtracting the product of the marginals gives two diagonal entries $-p(1-p)$ and a block with eigenvalues $p(1-p)\pm\sqrt{p(1-p)}$. For a mixed state, purification followed by a partial trace gives the bound by contractivity. If $p$ instead denotes the excitation in the reset basis, then $d\le p(1-p)$, and Eq.~\eqref{eq:pop} gives $p\le\epsilon/2$ for every input. Every pure-bath dilation embeds the minimal Stinespring environment isometrically \cite{watrous}. The same isometry acts on the joint state and the product of its marginals, preserving their trace distance.

\begin{figure*}[t]
\includegraphics[width=0.91\textwidth]{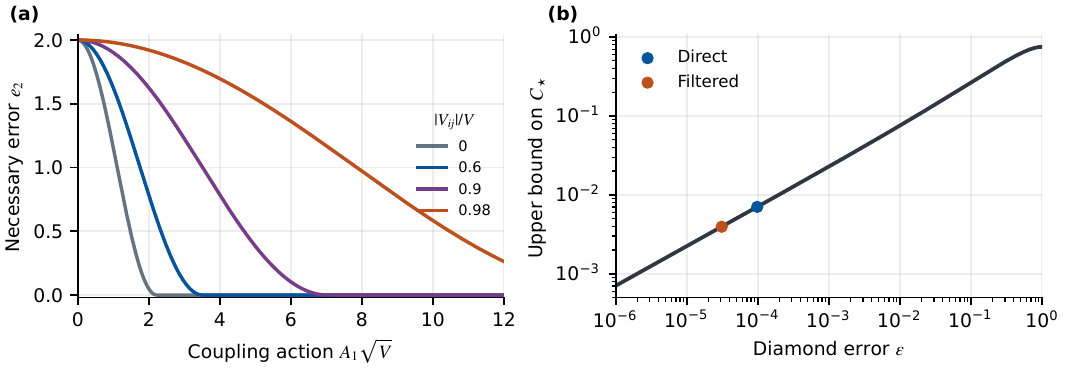}
\caption{Shared-port error floor and terminal qubit--bath correlation. (a) Diamond-error floor for two equally controlled qubits with equal port variances, from Theorem~\ref{thm:pair}. (b) Correlation ceiling in Eq.~\eqref{eq:corr} and the bounds for the two single-qubit designs.}\label{fig:collective}
\end{figure*}

A pure qubit output forces a product with the bath. Near that limit, a small second Schmidt weight allows a joint coherence of order its square root. This gives the square-root scaling at small error in Fig.~\ref{fig:collective}(b). The certified errors in Table~\ref{tab:main} imply $C_\star<7.04\times10^{-3}$ and $3.95\times10^{-3}$ for the direct and filtered designs, respectively.

The envelope leaves room for different physical baths to retain different amounts of correlation. For example, swapping the qubit with a thermal bath qubit of occupation $q$ gives the product $\tau_E\otimes\rho$ in system--bath order. A subsequent controlled phase leaves the same replacement channel. For input $|+\rangle$, it correlates the two system labels with orthogonal bath states and gives $C=2q(1-q)$. A bath measurement followed by conditional qubit tomography lower-bounds the physical correlation by contractivity.

For a pure prepared bath, the determinant bound is exact on pure inputs. To maximize it for a high-fidelity reset, use the parity-covariant Choi coordinates $p_0,p_1,a,b$ (see \appref{app:diamond-readout}). For a pure input of excited population $z$ and coherence $\rho_{01}=e^{i\phi}\sqrt{z(1-z)}$, let $p(z)=(1-z)p_0+zp_1$. Then
\begin{equation}
d(z,\phi)=p(z)[1-p(z)]-z(1-z)|a e^{i\phi}+b^*e^{-i\phi}|^2 .
\end{equation}
If $q=\max(p_0,p_1)\le1/2$, the determinant is largest at the basis input attaining $q$, where it equals $q(1-q)$. That input saturates the envelope for all inputs, including mixed ones. At zero temperature in this regime, a correlation budget $C_\star\le c$ with $0\le c\le3/4$ imposes $q\le q_c$. Here $q_c\in[0,1/2]$ solves $\sqrt{q_c(1-q_c)}+q_c(1-q_c)=c$. The speed bound in Theorem~\ref{thm:speed} then uses the tighter population allowance $\min(\epsilon/2,q_c)$.

Equation~\eqref{eq:combined} links the correlation left by the maximally mixed input to the heat of the same pulse. The bath can also store input information after the qubit and bath have become uncorrelated. A later probe can detect that stored information (see \appref{app:corr}).

\section{Universal reset through a shared bath}\label{sec:collective}
For one qubit, transfer to the bath can purify the output and leave it nearly uncorrelated with the environment. With several qubits on a shared port, the field acts on collective combinations and can have zero matrix elements out of a whole sector. For $n$ qubits, define $\R_{0^n}(\rho)=|0^n\rangle\langle0^n|\tr\rho$ and $e_n=\|\Phi_T-\R_{0^n}\|_\diamond$. For a linear bath, replace the scalar kernel by $u_i(t)u_j(s)C_{ij}(t-s)$, with $C_{ij}(t-s)=\langle B_i(t)B_j(s)\rangle$. The influence functional in Eq.~\eqref{eq:if} then uses a quadratic form in the two vectors of sources.
\begin{theorem}[Shared-port obstruction]\label{thm:dark}
If two qubits see the same field and have identical longitudinal frequencies and transverse coupling controls, and the other Hamiltonian terms preserve their singlet sector, the full reset error is $2$. For permutation-symmetric groups of sizes $n_a$ with conserved group projectors, the success probability from $I/2^n$ is at most $2^{-n}\prod_a(n_a+1)$.
\end{theorem}
The singlet is annihilated by $X_i+X_j$ and $Z_i+Z_j$, and its sector is orthogonal to $|0^n\rangle$. For each permutation-symmetric group, the target lies in the fully symmetric subspace of dimension $n_a+1$. The initial weight in the product of those subspaces bounds the reset probability from $I/2^n$. Both statements follow from spin symmetry of the full transverse Hamiltonian \cite{dicke,zanardi,lidar}. A stronger collective field can accelerate transfer within the symmetric sector while leaving the excluded weight unchanged.

With unequal controls or fields, the pair can leave the protected sector. The rate is constrained by the differential field variance. Set $V_{ij}=\operatorname{Re}C_{ij}(0)$ and define
\begin{equation}
v_{\eta,ij}=u_i^2V_{ii}+u_j^2V_{jj}-2\eta u_i u_j V_{ij},\qquad\eta=\pm1.\label{eq:vpair}
\end{equation}
For two qubits take $M_{\eta,ij}=\sqrt{v_{\eta,ij}}$. For a spectator $k$, define the differential response
$D_{\eta,ij;k}(t,s)=\operatorname{Im}[u_i(t)C_{ik}(t-s)-\eta u_j(t)C_{jk}(t-s)]$.
Its time integral bounds the field sourced by spectators, giving
\begin{equation}
M_{\eta,ij}=\sqrt{v_{\eta,ij}}+\int_0^t\!\dd s\sum_{k\ne i,j}|u_k(s)D_{\eta,ij;k}(t,s)|.\label{eq:spectator}
\end{equation}
\begin{theorem}[Necessary symmetry breaking]\label{thm:pair}
Assume finite thermal field variances and linear Gaussian bath coordinates. The Hamiltonian consists of the free bath, longitudinal qubit frequencies, and the transverse couplings $\hbar u_k X_k B_k/2$. Then with
\begin{equation}
D_{\eta,ij}=\tfrac12\int_0^T\sqrt{(\omega_i-\omega_j)^2+M_{\eta,ij}^2}\dd t,
\end{equation}
$e_n\ge\max_{i<j,\eta}2\cos^2(\min\{D_{\eta,ij},\pi/2\})$. Every $\epsilon$-reset requires $D_{\eta,ij}\ge\arccos\sqrt{\epsilon/2}$ for both signs and all pairs.
\end{theorem}
Use a reference Hamiltonian with the mean pair frequency and pair interaction $\hbar(X_i+\eta X_j)(u_i B_i+\eta u_j B_j)/4$. A frequency detuning couples the protected state to the orthogonal Bell state in the one-excitation sector. A differential transverse field couples it to the zero- and two-excitation sector. These two amplitudes add in quadrature in the instantaneous ray speed. Equation~\eqref{eq:spectator} adds the field sourced by spectators to the root-mean-square free field. Integrating the ray speed bounds how far the pair can leave the protected sector (see \appref{app:corr}). For equal pair frequencies, identical coupling envelopes, equal marginal variances $V$, and no spectators, the necessary condition becomes
\begin{equation*}
 A_1\sqrt{2V(1-|V_{ij}|/V)}\ge2\arccos\sqrt{\epsilon/2}.
\end{equation*}
As $|V_{ij}|/V$ approaches one, the fields seen by the two qubits become more alike up to a sign. The corresponding differential field shrinks, so a fixed coupling action can rotate less population out of one Bell sector. The resulting error floor rises toward two in Fig.~\ref{fig:collective}(a).

The same shared bath must absorb the entropy removed from the qubits. For $d_S=2^n$ and a maximally mixed input, an $\epsilon$-reset removes at least $\ln d_S-g_{d_S}(\delta)$, where $g_d(\delta)=h_2(\delta)+\delta\ln(d-1)$ and $\delta=\epsilon/2\le1-1/d_S$. With $A_\Sigma=\sum_i\int_0^T |u_i|\dd t$, a common field gives
\begin{gather}
k_B\vartheta[\ln d_S-g_{d_S}(\delta)+2C_{\rm mix}^2]\le Q_{\rm mix},\notag\\
Q_{\rm mix}\le \frac{\hbar}{4}M_{1,+}A_\Sigma^2.\label{eq:multiheat}
\end{gather}
For distinct ports, replace $M_{1,+}A_\Sigma^2$ by $\sum_{ij}A_i A_j\int_0^\infty\nu(1+n_\beta)|J_{ij}(\nu)|\dd\nu$, where $J_{ij}$ is the positive semidefinite spectral matrix and $A_i=\int_0^T|u_i|\dd t$. A port can have enough heat capacity to satisfy Eq.~\eqref{eq:multiheat} while transferring no population from a protected sector. Proposition~\ref{prop:near} extends this obstruction to a nearly conserved projector containing the target.

\section{Discussion}\label{sec:discussion}
Engineering a readout spectrum changes both the rate at which a qubit can transfer population and the frequencies at which the bath can receive it. The speed bound depends on the total field variance. The heat floor depends on where that variance lies in frequency. If the low-frequency modes reach their occupation cap, the remaining population must go to modes that cost more energy per quantum. In the two readout designs, the filtered pulse deposits an estimated heat close to its spectral floor. The direct spectrum leaves more capacity below the frequencies the pulse uses, which lowers the floor and widens the gap to the estimated heat.

Those same low-frequency modes are also the most sensitive to temperature. Tunable Purcell filters provide a way to vary the spectrum sampled by a reset pulse \cite{xiao2026}. At each filter setting, one can keep the spectrum and executed waveform fixed while measuring the change in diamond reset error by process tomography across temperature. Over $19.5$--$20.5$ mK, Eq.~\eqref{eq:temp} gives a slope bound about 46 times larger for the direct benchmark than for the filtered one. The comparison tests the combined effect of thermal spectral weight and the action of the waveform used to sample it.

At a shared port the same analysis must also account for which input states the field can reach. Under the same exchange-symmetric pulse, the singlet is dark and its symmetric Bell partner couples to the ground-state sector. With identical couplings to the same field, a constant detuning $\Delta f$ mixes the two Bell states. Theorem~\ref{thm:pair} gives a singlet survival probability of at least $\cos^2(\min\{\pi|\Delta f|T,\pi/2\})$. A detuning sweep with Bell-state tomography can measure the protected population and compare it with this survival bound.

Temperature and detuning enter the continuous process tensor through different parts of the model. Temperature changes the bath kernel, while detuning changes the system evolution that samples it. This separation also allows the process description to accommodate other sets of transitions. Contracting the same Gaussian kernel with the transition operators of a multilevel transmon \cite{koch} would describe reset of the logical transition and population transfer out of leakage levels in an engineered dissipative band \cite{wideband2025}. For an effective two-level transition with the transverse coupling and Gaussian bath of Eq.~\eqref{eq:H}, the spectral bounds also apply to platforms such as silicon spin--photon interfaces and cavity-coupled color centers \cite{mispin2018,riedel2017}. In each setting the local spectrum constrains the pace and energy cost of transfer, while the coupling operators determine which sectors can participate.
\appendix
\section{Local circuit response and thermal spectrum}\label{app:circuit}
The qubit samples the dissipative response at the readout coordinate. In mass-normalized coordinates, a force $F_r$ applied there produces displacements $x_r,x_f$ satisfying
\begin{equation}
\begin{pmatrix}D_0&\lambda\\\lambda&D_f\end{pmatrix}
\begin{pmatrix}x_r\\x_f\end{pmatrix}=\begin{pmatrix}F_r\\0\end{pmatrix}.
\end{equation}
The positive quadratic network requires $\lambda^2<\omega_r^2\omega_f^2$. Eliminating $x_f$ gives Eq.~\eqref{eq:suscept}. The imaginary part of $\chi_{rr}$ is the port loss. Explicitly,
\begin{align}
\operatorname{Im}\chi_{rr}^{\rm d}&=\frac{\kappa_r\nu}{|D_r|^2},&
\operatorname{Im}\chi_{rr}^{\rm f}&=\frac{\lambda^2\kappa_f\nu}{|D_0D_f-\lambda^2|^2}.
\end{align}
The local fluctuation--dissipation relation gives the Bose weights in Eq.~\eqref{eq:thermal} \cite{kubo}. In the direct circuit the readout coordinate itself is damped. In the filtered circuit a force at the readout port reaches the line through the filter, accounting for the additional frequency dependence of the loss. In this normalization the direct spectral density tends to $4g^2\delta(\nu-\omega_r)$ as the linewidth vanishes. For a passive network with several independent dissipative ports, the transfer amplitudes into those ports decompose the local loss and give a positive semidefinite spectral matrix at every positive frequency. Equation~\eqref{eq:suscept} includes static reactive shifts in the physical frequencies and uses broadband resistive line terminations.

\section{Continuous process tensor and Gaussian contraction}\label{app:comb}
\subsection{Process, instrument, and boundary conditions}
The covariance in Eq.~\eqref{eq:thermal} sets the bath part of the process. To specify how the system and control enter, fix $u$ and let $\mathcal G_0(t,s)$ denote the joint propagator of Eq.~\eqref{eq:H} with $H_S$ turned off. The continuous process tensor records its response to local interventions at ordered times \cite{wassner}. For $0<t_1<\cdots<t_n<T$, insert $\mathcal A_j\otimes\mathrm{id}_E$ between the corresponding propagators and trace over the bath at $T$. The resulting multilinear map retains the initial and final system legs, and it acts as the identity on any spectator reference. Contracting its two open legs with a Bell input and keeping the output gives the Choi readout. Inserting probes in the controlled process and tracing the output gives the correlation readout in \appref{app:heat-readout}.

For a time-smeared instrument $I$ and a cPT difference $\Delta\Upsilon$, the outcome map obeys $\|I(\Delta\Upsilon)\|_1\le\|I\|\|\Delta\Upsilon\|_\Gamma$. The continuum dilation theorem supplies bounded-Hamiltonian approximations in this process norm under its stated hypotheses \cite{fuksa}. For the linear bath, the Gaussian covariance fixes the coefficients of this process. Its Wick expansion leads to a finite auxiliary hierarchy for waveform search. Once a pulse is fixed, a positive oscillator-chain representation and the kernel bridge in \appref{app:chain-bridge} give the terminal error certificate.

\subsection{Wick evaluation and control insertions}
Write $S=\sigma_x/2$ and $C_\vartheta(t-s)=\tr_E[B(t)B(s)\tau_E]$. The local generator of the frequency instrument is $\mathcal L_S(t)=-i[H_S(t),\cdot]/\hbar$.
The initial state is a product with a zero-mean Gaussian bath, and the coupling is linear in $B$. For forward and backward spin histories, let $s_{+,i}$ and $s_{-,i}$ be their coupling eigenvalues on $I_i=[t_i,t_{i+1}]$, and set $\xi_i=s_{+,i}-s_{-,i}$ and $\eta_i=s_{+,i}+s_{-,i}$. The ordered kernel blocks are
\begin{align}
Q_{ij}&=\int_{I_i}\!dt\int_{I_j}\!ds\,u(t)u(s)C_\vartheta(t-s), &&i>j,\\
Q_{ii}&=\int_{t_i}^{t_{i+1}}\!dt\int_{t_i}^{t}\!ds\,u(t)u(s)C_\vartheta(t-s).
\end{align}
Gaussianity evaluates the bath trace exactly. Expanding the forward and backward propagators in the linear coupling gives pair contractions of the bath operators. Odd moments vanish, and every even moment is a sum over pairings. Resumming the connected second cumulant exponentiates these pair contractions; splitting the ordered double integral over the intervals gives
\begin{align}
\mathcal F[s_+,s_-]
 &=\exp\!\left[-\sum_{i\ge j}\xi_i
 \left(\operatorname{Re}Q_{ij}\,\xi_j
 +i\operatorname{Im}Q_{ij}\,\eta_j\right)\right].
\label{eq:cpt-influence}
\end{align}
The exponential contains every Wick order. Its off-diagonal blocks retain correlations between distinct intervals; multiplying separately reduced interval channels would discard these memory terms and change the cPT.

In the $S$ eigenbasis, each insertion of $\mathcal L_S(t)$ flips the forward or backward branch. For ordered times $t_0=0<t_1<\cdots<t_n<T$, let $\mathcal V_j=(\mathcal L_S(t_j)\otimes\mathrm{id}_E)\mathcal G_0(t_j,t_{j-1})$. The order-$n$ contribution to the instrument contraction at input $\rho$ is
\begin{equation}
\int_{0<t_1<\cdots<t_n<T}\!\dd^nt\,\tr_E\bigl[\mathcal G_0(T,t_n)\mathcal V_n\cdots\mathcal V_1(\rho\otimes\tau_E)\bigr].\label{eq:dyson}
\end{equation}
Each frequency insertion flips one of the two histories. Between insertions the histories stay constant, so Eq.~\eqref{eq:cpt-influence} evaluates the bath trace for the entire sequence. At order $n$, the propagator norm gives the bound $a^n/n!$, with $a=\int_0^T\|\mathcal L_S(t)\|_\diamond\dd t$. The series converges in complete trace norm for bounded integrable qubit control. This identifies its sum with the open channel in Eq.~\eqref{eq:comb}.

\subsection{Auxiliary hierarchy and pulse gradients}\label{app:hierarchy}
The same pair contractions give a differential representation of the bath memory. For pulse search, approximate $C(t)$ on positive times by $\sum_{j=1}^{m}c_j e^{-z_jt}$. Along a forward and backward path, the causal variables $w_\mu(t)$ obey $\dot w_\mu=-z_\mu w_\mu+f_\mu(t)$ and start at zero. Here $\mu$ runs over both branches: $f_{j,+}=c_jq_+$, $f_{j,-}=-c_j^*q_-$, with exponents $z_j,z_j^*$, respectively. Their sum is $\int_0^t R_q(t,s)\dd s$ for the fitted kernel of Eq.~\eqref{eq:if}. Differentiating $\mathcal F\prod_\mu w_\mu^{k_\mu}$ gives a diagonal decay $-\sum_\mu k_\mu z_\mu$, an upper-tier term from $\dot{\mathcal F}=-q_\Delta(\sum_\mu w_\mu)\mathcal F$, and lower-tier terms $k_\mu f_\mu$ from differentiating the powers. Summing over the local frequency insertions yields $\dot y=A(t)y$. The root is the reduced state, and the auxiliary variables retain memory of the earlier path.

Only the root $P_{\rm root}y$ is populated initially. At tier $L$, setting the upper-tier terms beyond $L$ to zero closes the search equations. Conjugation interchanges the two path histories and their auxiliary branches, preserving total tier. The root therefore preserves Hermiticity. Its bath term is a commutator and has zero trace, so the root is also trace preserving. By parity, the diamond objective in Eq.~\eqref{eq:search-objective} uses a diagonal reference marginal. We maximize the trace norm of the resulting weighted Choi difference, including both eigenvalues of each Hermitian block. For a physical channel the blocks have nonpositive determinants and the expression simplifies (see \appref{app:diamond-readout}). On a differentiable branch, the diamond loss $F$ supplies the terminal condition for the adjoint,
\begin{align}
-\dot\Lambda&=A^\dagger\Lambda,\qquad
\Lambda(T)=P_{\rm root}^\dagger\partial_{P_{\rm root}y}F,\\
\partial_a J_L&=\int_0^T\operatorname{Re}\langle\Lambda,(\partial_a A)y\rangle\dd t .
\end{align}
Here $a$ is a spline coefficient. In the discretized search, the adjoint differentiates the time-stepping maps and then pulls those derivatives back to the spline coefficients. This isolates the finite-tier approximation used to construct the pulse \cite{dunn,krug,vadimov}. With the pulse fixed, the next step is to enclose the terminal readout in the physical bath.

\section{Error bounds for continuous-process readouts}\label{app:cert}
\subsection{Physical chain representation and kernel bridge}\label{app:chain-bridge}
The two thermal branches in Eq.~\eqref{eq:thermal} define a positive measure $\mu$ on the real frequency axis. At frequencies $+\nu$ and $-\nu$ with $\nu>0$, its weights per $\dd\nu$ are $J(1+n_\beta)$ and $Jn_\beta$, respectively. The field variance is its total mass. A chain construction also probes higher moments: for direct readout the $\nu^{-3}$ tail makes the second moment infinite. We therefore approximate the covariance on the pulse interval by that of a finite positive measure,
\begin{equation*}
 C_R(\tau)=\sum_{j=1}^{m_R}w_j e^{-i\nu_j\tau},\qquad w_j>0,\quad \nu_j\in\mathbb R.
\end{equation*}
For example, discard the tails outside a compact interval and place the mass of each remaining bin at one frequency in that bin. For $|\tau|\le T$, the covariance error is at most the discarded mass plus $T$ times the maximum bin width times the retained mass. Tridiagonalizing $\operatorname{diag}(\nu_j)$ from the normalized vector proportional to $(\sqrt{w_j})_j$ gives a finite Jacobi chain with exactly the covariance $C_R$. Only its first site couples to the qubit. Splitting the measure into bands gives one such site per band. Each oscillator retains its full Fock space at this stage.

For a fixed pulse, Theorem~\ref{thm:stable} bounds the distance between the physical channel $\Phi$ and the chain channel $\Psi_R$ by
\begin{equation}
 r_R=\int_{\Delta_2}\!|u(t)u(s)|\,|C_\vartheta(t-s)-C_R(t-s)|\,\dd s\dd t.
 \label{eq:chain-bridge}
\end{equation}
Here $4\|X/2\|_\infty^2=1$. In practice we bound the covariance difference on intervals of the lag $t-s$ and weight each bound by the integral of $|u(t)u(s)|$ over the corresponding strip of the time triangle. Subtracting the local Taylor polynomials before bounding the difference retains the cancellation between the two spectra. Bounds for successive spectral approximations add by the triangle inequality.

To prove the kernel estimate, write $D(K)=4\|S\|_\infty^2\int_{s<t}|K(t,s)|\,\dd s\dd t$ on the pulse interval. Each Wick pair has four choices of forward and backward branches. Summing over interleavings of $k$ pairs integrates over $k$ ordered triangles with a factor $1/k!$ for relabeling the pairs. Thus the sum of the absolute norm bounds at order $2k$ is at most $D(K)^k/k!$. For $K_1=K_0+\Delta K$ the expanded series is dominated by $\exp[D(K_0)+D(\Delta K)]$, which permits regrouping by the number of difference pairs.

Keep the vertices of those pairs in time order. Summing all other contractions restores joint propagation on the same reference bath between successive vertices, including correlations across the marked times. Unitary conjugation preserves the trace norm even with an untouched reference. Each marked vertex acts by left or right multiplication by $S$, so $k$ difference pairs contribute at most $D(\Delta K)^k/k!$. Summing over $k\ge1$ gives $e^{d_K}-1$. The interpolation in Sec.~\ref{sec:stability} then gives the linear bound. Fixed local insertions multiply this estimate by the product of their complete trace norms. In particular, the two left multiplications used to read out heat have norm one.

\subsection{Trajectory and adjoint certificates}

The kernel bridge leaves a trajectory problem on the finite chains. To read the terminal channel, propagate a Bell input with a passive reference qubit. For that joint trajectory, write $\dot\psi=A\psi$ with $A=-iH/\hbar$. Let $y$ be a piecewise-polynomial reconstruction of a trajectory confined to a finite occupation domain. Its differential residual is $r=Ay-\dot y$, and its jump at an internal cut is $[y]_j=y(t_j^+)-y(t_j^-)$. With $e(t)=\psi(t)-y(t)$ and the signed residual measure $\dd\mathcal R_y(t)=r(t)\dd t-\sum_j[y]_j\delta_{t_j}(\dd t)$, variation of constants gives
\begin{equation}
e(T)=U(T,0)e(0)+\int_{(0,T)} U(T,t)\dd\mathcal R_y(t).\label{eq:fullres}
\end{equation}
This identity separates the local equation defect from the mismatch at the auxiliary boundary. Unitarity gives the trajectory bound
\begin{equation}
\|e(T)\|\le \|e(0)\|+\int_0^T\|r(t)\|\,dt+\sum_j\|[y]_j\|.
\label{eq:residual-norm}
\end{equation}
The residual includes both the projected equation defect and leakage across the Fock boundary. If $\|e(T)\|\le\eta$, expanding the two Bell-output projectors and tracing out the bath bounds the normalized Choi trace-norm error by $(2+\eta)\eta$. For a qubit input the diamond error is at most twice this value \cite{watrous}.

For a sharper estimate of a Hermitian Choi observable $O$, take the exact backward vector $z(t)=U(T,t)^\dagger O y(T)$, where $O$ acts trivially on the bath. With matched initial data, the linear readout correction is $2\operatorname{Re}\int\langle z,\dd\mathcal R_y\rangle$. For a reconstructed $\widehat z$, set $b_z\ge\sup_t\|z(t)-\widehat z(t)\|$, including one-sided limits at the cuts. The backward version of Eq.~\eqref{eq:residual-norm} bounds $b_z$. The observable enclosure is then
\begin{align}
|\langle O\rangle_\psi-\langle O\rangle_y|
&\le 2\left|\operatorname{Re}\int\langle\widehat z,\dd\mathcal R_y\rangle\right|\notag\\
&\quad+2 b_z\eta+\|O\|_\infty\eta^2 ,
\label{eq:adjoint-bound}
\end{align}
where $\eta$ bounds the full forward defect in Eq.~\eqref{eq:residual-norm}. The last term bounds the quadratic correction in the forward error. For a sharper bound, a forward defect at time $t$ need only be paired with backward defects between $t$ and $T$. In particular, the boundary source lies outside the retained space and is orthogonal to $\widehat z(t)$. Its contribution to the linear term is at most twice its norm times the accumulated backward error from $T$ to $t$. We apply this estimate separately to the two reference columns.

For a reconstructed terminal map $\widehat\Psi_R$, let $s_R$ bound its diamond distance from the exact chain channel, including the error in evaluating the terminal matrix. The spectral and trajectory errors enter at different stages:
\begin{equation}
 \big|e-\|\widehat\Psi_R-\R_0\|_\diamond\big|\le r_R+s_R.
 \label{eq:readout-budget}
\end{equation}
When different chains resolve different Choi entries, we apply Eq.~\eqref{eq:chain-bridge} to each entry before combining the results.

\subsection{Terminal bounds for the two readout designs}
For filtered readout, a single 48-site chain resolves the full channel. We reconstruct the Bell trajectory with piecewise polynomials of degree 16, retaining at most seven quanta in total and at most three beyond the first site. In units of $10^{-5}$, the reconstructed diamond error lies in $[2.367429,2.521395]$, with spectral and trajectory radii at most $0.103217$ and $0.462314$, respectively. Equation~\eqref{eq:readout-budget} thus places the physical error in $[1.8018,3.0870]\times10^{-5}$.

For direct readout, the most sensitive quantity is the final excitation probability $p_1$ for an initially excited qubit. We separate the three modes with $0.95\le\nu/(2\pi\times5\,\mathrm{GHz})<1.14$ from the rest of the 216-site reference. Both bands couple to the qubit throughout the pulse. The dominant boundary source in the excited-input column leaves the qubit in the ground state and all three bath quanta outside the resonant band. Its rapid phase evolution suppresses transfer back to the excited state.

Let $D=D_{\rm in}\oplus D_b$ be the direct sum of the two Jacobi matrices and $P_b$ the projection onto the off-resonant one-particle space $\mathcal K_b$. The free evolution preserves the source subspace
\begin{equation*}
 \mathcal H_{g,3}=|0\rangle\otimes|{\rm vac}\rangle_{\rm in}\otimes\operatorname{Sym}^3(\mathcal K_b),
\end{equation*}
since it conserves the number of quanta in each band. In angular-frequency units write $H_0=H_S/\hbar+\mathrm d\Gamma(D)$ and $V(t)=u(t)X\otimes[a(g)+a^\dagger(g)]$. The combined port vector $g$ absorbs the factor $1/2$ in Eq.~\eqref{eq:H}. Let $U_0$ and $U$ propagate $H_0$ and $H_0+V$, respectively, and set $P_e=|1\rangle\langle1|$ and $\sigma_+=|1\rangle\langle0|$. To retain the phase of the source, solve the two terminal-value equations
\begin{equation}
\dot x_\pm+i[\omega_q(t)\pm D]x_\pm=u(t)g,\qquad x_\pm(T)=0.
\label{eq:primitive-mode}
\end{equation}
They define the anti-Hermitian operator
\begin{equation}
S(t)=\sigma_+\!\left[a^\dagger(x_+)+a(\overline{x_-})\right]-\mathrm{h.c.}
\label{eq:primitive-operator}
\end{equation}
For a unit vector $v_s\in\mathcal H_{g,3}$, only the raising term acts on $U_0(t,s)v_s$. Equation~\eqref{eq:primitive-mode} gives $(\partial_tS+i[H_0,S])U_0(t,s)v_s=V(t)U_0(t,s)v_s$. Since $P_eU_0(T,s)v_s=0$, Duhamel's formula reduces the excited amplitude to an integral of this source. Integrating the derivative of $U(T,t)S(t)U_0(t,s)v_s$ and using $S(T)=0$ yields
\begin{equation}
\begin{aligned}
\|P_eU(T,s)v_s\|&\le \|S(s)v_s\|+\int_s^T\|R(t,s)\|\dd t,\\
R(t,s)&=P_eU(T,t)V(t)S(t)U_0(t,s)v_s.
\end{aligned}
\label{eq:primitive-source}
\end{equation}
The first term reaches the two- and four-particle sectors. Set $\alpha=\|x_+\|$, $\beta=\|P_bx_+\|$, $\gamma=\|P_bx_-\|$, $G=\|g\|$, and $G_b=\|P_bg\|$. The canonical commutation relation gives
\begin{align*}
A&=\sqrt{\alpha^2+3\beta^2},\qquad M=\sqrt{3}\,\gamma,\\
\|S(s)v_s\|&\le\sqrt{A^2+M^2}.
\end{align*}
In the integral, $V(t)S(t)$ returns the qubit to the ground state. To bound the bath part, factor out $u(t)$ and set $w_+=a^\dagger(x_+)U_0(t,s)v_s$. The one-particle sector is bounded by $R_2=\sqrt{2}G_bM$. Commuting annihilators through creators bounds the two terms in the three-particle sector by $R_0=G\alpha+\sqrt{3}G_b\sqrt{\alpha^2+2\beta^2}$ and $R_1=\sqrt{G^2+2G_b^2}M$. In the five-particle sector the canonical commutation relation gives
\begin{equation*}
\|a^\dagger(g)w_+\|^2=G^2\|w_+\|^2+\|a(g)w_+\|^2\le G^2A^2+R_0^2.
\end{equation*}
The sectors are orthogonal. Restoring the coupling at the second interaction time gives $\|V(t)S(t)U_0(t,s)v_s\|\le |u(t)|B$, with
\begin{equation*}
B=\sqrt{G^2A^2+R_0^2+(R_0+R_1)^2+R_2^2}.
\end{equation*}
On the one-, three-, and five-particle sectors, the field norm is at most $G\sqrt{11+\sqrt{20}}$, obtained from the largest row sum of the squared-field comparison matrix. Comparing the remaining evolution with free propagation therefore gives
\begin{equation*}
\begin{aligned}
\|R(t,s)\|&\le |u(t)|B\sin\!\bigl(\min\{\Omega(t),\pi/2\}\bigr),\\
\Omega(t)&=G\sqrt{11+\sqrt{20}}\int_t^T|u(r)|\dd r.
\end{aligned}
\end{equation*}
Piecewise-polynomial enclosures of $x_\pm$ include their residuals and jumps through Eq.~\eqref{eq:residual-norm}. Inserting this bound into Eq.~\eqref{eq:primitive-source} limits how much the off-resonant three-particle source can feed the terminal excited sector. The primitive retains phase cancellation during propagation. The other boundary sectors use field-norm propagation bounds.

In the excited-input column, decompose the boundary source into its excited component $h_e$, its projection $h_{g,3}$ onto $\mathcal H_{g,3}$, and the remaining ground component $h_{g,r}$. With at most five quanta retained, parity restricts $h_{g,r}$ to the one-, three-, and five-particle sectors. Its transfer factor is bounded by $f_r(t)=\sin(\min\{\Omega(t),\pi/2\})$. On $\mathcal H_{g,3}$, creation and annihilation give orthogonal outputs, so the squared field norm is at most $G^2+6G_b^2$. Replacing $G\sqrt{11+\sqrt{20}}$ in $\Omega$ by $\sqrt{G^2+6G_b^2}$ gives a sharper angle bound. Let $f_3$ be the smaller of this bound and the estimate from Eq.~\eqref{eq:primitive-source}. The boundary contribution to the excited amplitude is at most
\begin{equation*}
 \int_0^T\!\big(\|h_e\|+f_3\|h_{g,3}\|+f_r\|h_{g,r}\|\big)\dd t .
\end{equation*}
Adding the initial, reconstruction, and jump defects in Eq.~\eqref{eq:fullres} gives an amplitude radius $\eta_1\le2.394730\times10^{-3}$. For $P_{e1}=P_e\otimes|1\rangle\langle1|_R$ on the qubit and reference, the reconstruction gives $\|P_{e1}y(T)\|\le1.311759\times10^{-3}$. Hence
\begin{equation*}
 p_{1,\rm split}\le 2\big(\|P_{e1}y(T)\|+\eta_1\big)^2\le2.747857\times10^{-5}.
\end{equation*}
The factor of two removes the weight of the excited input in the normalized Bell state. The unsplit chain gives tighter bounds on the other three quantities entering the diamond distance.

\subsection{Parity-resolved diamond readout}\label{app:diamond-readout}
The population and coherence intervals enter the terminal error through two parity blocks. Let $p_i=\langle1|\Phi(|i\rangle\langle i|)|1\rangle$ and write $\Phi(|0\rangle\langle1|)=a|0\rangle\langle1|+b|1\rangle\langle0|$. Twirling a feasible pair of the diamond-norm semidefinite program over parity leaves an optimal diagonal reference marginal $\operatorname{diag}(x,1-x)$. In this basis the weighted Choi difference splits into two Hermitian blocks. In the $(|00\rangle,|11\rangle)$ block the diagonal entries are $-xp_0$ and $(1-x)p_1$; the other block has diagonal entries $-(1-x)p_1$ and $xp_0$ in the order $(|01\rangle,|10\rangle)$, with output index first. The off-diagonal entries have moduli $|a|\sqrt{x(1-x)}$ and $|b|\sqrt{x(1-x)}$, respectively. Both determinants are nonpositive, so their trace norms give
\begin{align}
e&=\max_{0\le x\le1}\sum_{c\in\{a,b\}}\sqrt{k(x)^2+4|c|^2 x(1-x)},\label{eq:parity}\\
k(x)&=x p_0+(1-x)p_1.\notag
\end{align}
The endpoints of Eq.~\eqref{eq:parity} test the two basis populations. Interior points also probe coherence transfer. These two contributions respond differently to a change of bath. Let $r_i$ bound $\|\Phi-\Psi_i\|_\diamond$ for chain $i$. The output difference for a basis input is traceless, so $|p_j-p_{j,i}|\le r_i/2$. For the coherence input $E_{01}=|0\rangle\langle1|$, the two off-diagonal entries give the two singular values in modulus. Since $\|E_{01}\|_1=1$,
\begin{equation}
 |a-a_i|+|b-b_i|=\|(\Phi-\Psi_i)(E_{01})\|_1\le r_i .
 \label{eq:joint-coherence}
\end{equation}
Thus a change of bath can shift both amplitudes, but their shifts share the same radius. To bound a complex chain amplitude, apply Eq.~\eqref{eq:adjoint-bound} to its real projection at an arbitrary phase. Changing the phase rotates the two reference columns of the adjoint seed by opposite phases. The propagator acts trivially on the reference, so the columnwise residual norm bounds are independent of that phase. Maximizing over the phase gives a disk for the complex amplitude.

Let $A_i,B_i$ bound $|a_i|,|b_i|$. Equation~\eqref{eq:joint-coherence} gives the additional constraint $|a|+|b|\le\min_i(A_i+B_i+r_i)$. For direct readout, the following bounds are in units of $10^{-5}$. The unsplit chain gives
\begin{equation*}
 p_{0,\rm unsplit}\le0.471669,\quad A_i=5.057830,\quad B_i=2.266964.
\end{equation*}
The unsplit and split spectral radii are at most $1.104961$ and $1.105737$, respectively. Combining the former with $p_{0,\rm unsplit}$ and the latter with $p_{1,\rm split}$ gives $p_0\le1.0241495$ and $p_1\le3.3007255$. The coherence moduli obey
\begin{equation*}
 |a|\le6.162791,\quad |b|\le3.371925,\quad |a|+|b|\le8.429755.
\end{equation*}
At fixed $x$, Eq.~\eqref{eq:parity} is nondecreasing in each coordinate and convex in the two moduli. Its maximum over these constraints occurs at the upper population bounds and one endpoint of the sloping edge: $(6.162791,2.266964)$ or $(5.057830,3.371925)$. For either endpoint, each summand $f_c(x)$ satisfies
\begin{equation*}
 f_c''(x)=-4|c|^2(p_0p_1+|c|^2)/f_c(x)^3\le0 .
\end{equation*}
The tangent to the sum therefore bounds it from above on $[0,1]$. For the two endpoints, the tangents at $x=0.416623$ and $0.423590$ have maxima below $9.76080$ and $9.58729$, respectively, in the same units. Restoring the scale gives $e\le9.761\times10^{-5}$ for direct readout (Table~\ref{tab:main}).

\section{Thermodynamic and control bounds}\label{app:thermo}
\subsection{Energy balance and spectral heat floor}\label{app:heat-floor}
A channel readout gives the entropy change of the qubit. To relate it to the energy taken up by the bath in Eq.~\eqref{eq:entropy}, write $D(\rho_E^f\|\tau_E)=\beta Q-[S(\rho_E^f)-S(\tau_E)]$ and use joint entropy conservation to relate the bath entropy change to the system entropy change and joint mutual information. For a continuum reservoir, apply the finite-mode inequality along a physical regularization with converging heat and local joint expectations. The qubit entropy converges in finite dimension. The correlation term passes to the lower bound by lower semicontinuity of the norm distance, which is the supremum of the expectation differences on norm-one observables of the joint algebra. Equation~\eqref{eq:entropy} in entropy-difference form assumes a reservoir Gibbs density operator and finite entropy differences. Positivity of $D$ and Pinsker's inequality give the lower bound in Eq.~\eqref{eq:combined}. Differentiating the driven joint energy gives the first law. The two terms in $\dot H$ set the positive power in the energy convention of Eq.~\eqref{eq:H}.

The energy balance does not specify which frequencies carry the heat. To resolve the occupation by frequency, let $\Psi_0$ be the initial system and doubled-vacuum vector. Write $c_+^2=J(1+n_\beta)$ and $c_-^2=Jn_\beta$. The Heisenberg equation for a mode of branch $\pm$ is $\dot a_{\nu,\pm}^H=\mp i\nu a_{\nu,\pm}^H-ic_\pm u X_H/2$. Integrate it and apply it to $\Psi_0$: the free term vanishes and the source term is proportional to
\begin{equation}
F(\pm\nu)=\int_0^T e^{\pm i\nu t}u(t)X_H(t)\Psi_0\dd t .
\end{equation}
Squaring gives $\dd\bar N_\pm=c_\pm^2\|F(\pm\nu)\|^2\dd\nu/4$. Since $X_H(t)$ is unitary, $\|F(\nu)\|\le A_1$ and Parseval gives $\int_{\mathbb R}\|F(\nu)\|^2\dd\nu=2\pi A_2$. The physical heat is $\hbar\int\nu(\dd\bar N_+-\dd\bar N_-)$: the doubled generator subtracts the energy of the undriven purifying copy. The positive branch alone gives the upper bound in Eq.~\eqref{eq:combined}.

To pass from a frequency window $I=[\delta,\Lambda]$ to the full bath, we must also track how the modes outside $I$ affect the qubit during the pulse. Denote quantities for the restricted bath by a subscript $I$. The omitted spectral mass $m_I=\int_{I^c}(c_+^2+c_-^2)\dd\nu$ bounds $|C_I-C_\vartheta|$ uniformly. Thus $d_{K,I}\le A_1^2m_I/2\to0$ as $\delta\downarrow0$ and $\Lambda\uparrow\infty$.

The squared amplitude depends on the qubit through $G_\rho(t,s)=\langle X_H(t)X_H(s)\rangle_{\rho,\beta}$. Each of its two left multiplications by $X$ has complete trace norm one. The insertion estimate in \appref{app:chain-bridge} therefore gives $|G_{\rho,I}(t,s)-G_\rho(t,s)|\le d_{K,I}$ on $\Delta_2$, and conjugation gives the same bound for $s>t$. Expanding the squared amplitude over the time square now gives
\begin{equation*}
 \sup_{\nu\in\mathbb R}\big|\|F_I(\nu)\|^2-\|F(\nu)\|^2\big|\le A_1^2 d_{K,I} .
\end{equation*}
On each branch the number and energy densities are bounded by $A_1^2c_\pm^2/4$ and $\hbar\nu A_1^2c_\pm^2/4$, respectively. Finite variance and a finite first spectral moment make both bounds integrable. Dominated convergence then gives the continuum occupations and heat.

The conserved operator $Z(-1)^{N_++N_-}$ is odd on the excited input and vacuum. The ground-state component of the evolved vector must therefore have odd bath occupation. Its probability is at least $s$ by Proposition~\ref{prop:pop}, so $\bar N_++\bar N_-\ge s$. At any cutoff $x$, the combined occupation in the entire negative branch and the positive branch below $x$ is at most $\mathcal N(x)$. The positive occupation above $x$ is consequently at least $[s-\mathcal N(x)]_+$. Integrating this tail in $x$ gives the positive-branch energy in frequency units. Subtracting at most $\mathcal E_-$ proves Eq.~\eqref{eq:heat}. This proof also gives the feasibility condition by taking $x\to\infty$.

The pointwise cap applies at each frequency separately. A finite pulse also has a fixed integrated squared amplitude, so the two thermal contributions share a Parseval budget. At positive temperature this gives
\begin{equation}
Q_1/\hbar\ge\sup_{\Omega\ge0}\bigg[s\Omega-\frac{A_1^2}{4}\int_0^\Omega(\Omega-\nu)J(\nu)\dd\nu-R_\beta(\Omega)\bigg],\label{eq:parseval}
\end{equation}
where $R_\beta$ is the lesser of
\begin{align}
&\frac{A_1^2}{4}\int_0^\infty Jn_\beta[(\Omega-\nu)_++\Omega+\nu]\dd\nu,\\
&\frac{\pi A_2}{2}\operatorname*{ess\,sup}_{\nu>0}J(\nu)n_\beta(\nu)(\Omega+\nu).
\end{align}
Subtract $\Omega(\bar N_++\bar N_-)$ from the heat integral in frequency units. The negative coefficients in the remaining integrals are $-(\Omega-\nu)_+$ for the positive branch and $-(\Omega+\nu)$ for the negative branch. The pointwise cap bounds their vacuum contribution. For the thermal contribution, use the tighter of the pointwise cap and the Parseval budget to obtain Eq.~\eqref{eq:parseval}.

\subsection{Heat as a two-time process readout}\label{app:heat-readout}
The heat floor uses the available occupation at each frequency. The heat of a specific pulse also depends on interference between emission amplitudes. To recover their relative phase, insert $\mathrm L_X(A)=XA$ at $s<t$ in the controlled cPT. The first insertion prepares $X\rho_{SE}(s)$. Joint propagation to $t$, a second multiplication by $X$, and the trace give $G_\rho(t,s)$. To express $\mathrm L_X$ in terms of instrument outcomes, set $P_\pm=(I\pm X)/2$, $\mathcal P_\pm(A)=P_\pm A P_\pm$, and let $\mathcal U_\pm$ conjugate by $e^{\mp i\pi X/4}$. Then $\mathrm L_X=\mathcal P_+-\mathcal P_-+i(\mathcal U_+-\mathcal U_-)/2$.

Expanding $\|F(\pm\nu)\|^2$ and using $G_\rho(s,t)=G_\rho(t,s)^*$ reduces the time square to the ordered triangle $\Delta_2=\{0<s<t<T\}$. The positive and negative mode energies give, respectively, the first and second terms of the heat kernel
\begin{align}
K_\beta(\tau)&=\int_0^\infty\nu J(\nu)\,b_\beta(\nu,\tau)\dd\nu ,\notag\\
b_\beta(\nu,\tau)&=(1+n_\beta)e^{-i\nu\tau}-n_\beta e^{+i\nu\tau} .
\end{align}
Writing $w(t,s)=u(t)u(s)K_\beta(t-s)$, the physical heat is
\begin{equation}
Q_\rho=\frac{\hbar}{2}\operatorname{Re}\int_{\Delta_2} w(t,s)G_\rho(t,s)\,\dd s\dd t .
\label{eq:cpt-heat}
\end{equation}
Linearity extends the result to mixed inputs.

The heat estimates in Table~\ref{tab:main} use the exponential representation in \appref{app:hierarchy}. The identity $K_\beta=i\partial_\tau C_\vartheta$ multiplies the $j$th exponential by $-iz_j$. This derivative acts on the free bath lag and inserts its energy weight. The envelope remains $u(t)u(s)$. To see how the heat integral reduces to a first-tier readout, define
\begin{equation*}
F_j(t)=\int_0^t u(s)c_j e^{-z_j(t-s)}G_\rho(t,s)\dd s.
\end{equation*}
The first tier carries the past insertion to $t$ with the exponential decay $e^{-z_j(t-s)}$. In a convention that absorbs the factors $-i$ and $+i$ of the forward and backward interaction vertices into the auxiliary operators, their contributions after taking the trace with $X$ are $-i F_j(t)/2$ and its conjugate. The $1/2$ is the coupling normalization in Eq.~\eqref{eq:H}. Weight these contributions by $z_j$ and $z_j^*$, respectively. Their sum is $\operatorname{Im}[z_jF_j(t)]$, which is integrated with the current factor $\hbar u(t)/2$ to estimate $Q_\rho$.

For a fixed physical weight, Cauchy--Schwarz bounds the readout error by
\begin{equation}
|Q_\rho-\widehat Q_\rho|\le\frac{\hbar}{2}\|w\|_{L^2(\Delta_2)}\|G_\rho-\widehat G_\rho\|_{L^2(\Delta_2)} .
\label{eq:cpt-heat-error}
\end{equation}
Let $a_X$ represent $\mathrm L_X$ in a fixed insertion basis and $\Delta\mathcal G_\rho$ collect the process differences for all basis pairs. Contracting with $a_X\otimes a_X$ bounds the last norm by $\|a_X\|_2^2\|\Delta\mathcal G_\rho\|_{L^2(\Delta_2;\ell^2)}$. For two physical Gaussian fields at fixed $H_S$, the argument in \appref{app:heat-floor} bounds the pointwise response difference by $d_K$ integrated up to $t$. If the weight is also approximated, use $\widehat w$ in Eq.~\eqref{eq:cpt-heat-error} and add $\hbar\|w-\widehat w\|_{L^1(\Delta_2)}/2$ since $|G_\rho|\le1$.

\subsection{Work, control constraints, and temperature slope}\label{app:work-temp}

Energy delivered to the bath can come from the initial qubit energy or from the control. In a resonant exchange model, a reset can draw all its transfer energy from the qubit. With a vacuum oscillator and interaction $\hbar g(t)V$, where $V=\sigma_+a+\sigma_-a^\dagger$, the bare Hamiltonian commutes with $V$. Its initially zero expectation stays zero, so the control power vanishes throughout a smooth pulse of area $\pi/2$ that transfers the excitation. Thus a strictly positive work floor depends on the allowed interaction.

For Eq.~\eqref{eq:multiheat}, sum the source vectors over ports. Each source vector has norm at most $A_i$ because the Heisenberg spin operator has norm one. The positive branch then gives the common-port heat cap. For distinct ports, bounding the off-diagonal source inner products by $A_iA_j$ gives the spectral matrix extension. The entropy and correlation terms bound the heat from below for the same maximally mixed input.

For the curvature bound in Sec.~\ref{sec:resources}, take $b(t)=t^2(T-t)^2/24$. Its fourth derivative is one, and $b$ and its first derivative vanish at both ends. Two integrations by parts and Cauchy--Schwarz give
\begin{equation}
 A_1^2=\left(\int_0^T\ddot b\ddot u\,\dd t\right)^2\le\frac{T^5}{720}\int_0^T|\ddot u|^2\dd t
\end{equation}
for nonnegative $u$. The speed bound on $A_1$ then gives the curvature constraint. With the zero-temperature correlation budget of Sec.~\ref{sec:corr}, the excited-input population is at most $\delta_* = \min(\epsilon/2,q_c)$. Its overlap with the uncoupled trajectory gives the same speed and curvature constraints with $\theta_\epsilon$ replaced by $\arccos\sqrt{\delta_*}$. The excited-state measurement also gives an unhalved trace distance of at least $2(1-\delta_*)$ from the uncoupled output. The kernel comparison in Theorem~\ref{thm:stable} therefore requires $A_C\ge 2(1-\delta_*)$.

The same coupling action enters the temperature bound through Eq.~\eqref{eq:temp}. Its spectral weight is set by the derivative of the Bose factor,
\begin{equation}
\partial_\vartheta n_\vartheta(\nu)=\frac{k_B}{\hbar\nu}\,g\!\left(\frac{\hbar\nu}{k_B\vartheta}\right),\qquad
g(x)=\left[\frac{x}{2\sinh(x/2)}\right]^2.\label{eq:bose}
\end{equation}
The function $g(x)$ decreases for $x>0$, so the hottest endpoint bounds the derivative on the interval. The static-response sum rule $\int_0^\infty J(\nu)\dd\nu/\nu=4g^2\omega_r\chi_{rr}(0)$ bounds the tail above a cutoff after multiplication by $g$ evaluated at the cutoff. For the direct and filtered pulses, the spline integrals give $A_1\le1.062344$ ns and $A_1\le0.537749$ ns. To obtain the slopes in Sec.~\ref{sec:stability}, bound $J(2\pi f)/f$ and the Bose weight on 1 MHz intervals up to 10 GHz, then apply the sum-rule tail bound at 20.5 mK.

\section{Physical correlations and protected pair sectors}\label{app:corr}
The heat balance accounts for final qubit--bath correlation. To study what the bath can retain even when this correlation vanishes, consider the channel $\widetilde\Phi$ retaining the physical bath and define $e_{SE}=\inf_\sigma\|\widetilde\Phi-(P_0\otimes\sigma)\tr\|_\diamond$. Partial trace gives $e\le e_{SE}$. Joint unitarity with a fixed independent bath preserves distinguishability of orthogonal inputs, so the triangle inequality gives $e_{SE}\ge1$. A perfect SWAP into a bath qubit prepared in $|0\rangle$ shows that $e=0$ and $C_\star=0$ can coexist with bath storage of the entire input.

To probe stored information, insert a causal break after reset by applying $A\mapsto P_0\tr A$ to the qubit and retaining the bath marginal. A subsequent probe can yield different outputs $\rho_Y^{(0)},\rho_Y^{(1)}$ for the two earlier inputs. For $m=\tfrac12\|\rho_Y^{(0)}-\rho_Y^{(1)}\|_1$, Pinsker's inequality gives $I(X:Y)\ge m^2/(2\ln 2)$ in bits for the fair earlier label $X$, since each conditional state has trace-norm distance $m$ from their mean. This quantifies the information recovered by the chosen probe after the qubit has been prepared in the same state for both input labels.

A shared decay port can instead leave input information in a protected qubit sector. The target projector bound makes the obstruction quantitative even when the sector is only approximately conserved.

\begin{proposition}[Nearly conserved target projector]\label{prop:near}
Let $P\ne I$ be a projection containing $P_G=|0^n\rangle\langle0^n|$ and set $\eta_P=\|\Phi^\dagger(P)-P\|_\infty$. Then $\tr[P_G\Phi(\rho)]\le\tr(P\rho)+\eta_P$, and $e_n\ge2[1-\eta_P]_+$. A surrogate channel at diamond distance at most $r$ changes $\eta_P$ by at most $r/2$.
\end{proposition}
The first bound follows from $P_G\le P$. For the second, start with an input orthogonal to $P$ and measure $P$ at the output. The target returns probability one for this measurement. For two trace-preserving channels the expectation difference is unchanged by centering the observable at $P-I/2$, whose norm is $1/2$. Applying this bound and the reverse triangle inequality for $\eta_P$ gives the surrogate result. The projector measures access to the target sector. Its small change bounds the probability that an input outside that sector can enter it.

For a qubit pair, Theorem~\ref{thm:pair} bounds the motion away from a dark Bell state through the Hamiltonian itself. Take $|D_\eta\rangle=(|01\rangle-\eta|10\rangle)/\sqrt2$. The operators $X_i+\eta X_j$ and $Z_i+Z_j$ annihilate this state. The reference evolution leaves the pair factored from the spectators and bath. The difference between the two Hamiltonians has terms proportional to $Z_i-Z_j$ and $X_i-\eta X_j$, which send the reference pair state into orthogonal directions. In the reference dynamics the pair term annihilates $|D_\eta\rangle$. Solving the field equation in that sector gives
\begin{equation*}
B_l^H(t)=B_l^{\rm free}(t)+\sum_{k\ne i,j}\int_0^t u_k(s)\operatorname{Im}C_{lk}(t-s)X_k^H(s)\dd s .
\end{equation*}
For linear bath coordinates, $[B_l^{\rm free}(t),B_k^{\rm free}(s)]=2i\operatorname{Im}C_{lk}(t-s)$ is a scalar. In the field equation, the spin couples with prefactor $u_k(s)/2$, giving the coefficient $u_k(s)\operatorname{Im}C_{lk}(t-s)$ in the source. The free differential field has initial rms $\sqrt{v_{\eta,ij}}$. The triangle inequality and $\|X_k^H(s)\|=1$ then give Eq.~\eqref{eq:spectator}. The angle bound leaves at least $\cos^2(\min\{D_{\eta,ij},\pi/2\})$ probability in the protected sector. Measuring that sector distinguishes the output from the target. The two choices of $\eta$ test both signs of the field correlation.

\section{Spline controls for the two readout designs}\label{app:controls}
For the single-qubit designs, the two splines specify when the coupling opens and which frequencies are sampled during transfer. The degree-five clamped splines use $s=t/T$ and internal knots $0.07,0.20,0.38,0.62,0.80,0.93$. Table~\ref{tab:coeffs} lists the six interior coefficients for the pulses in Fig.~\ref{fig:controls}. The first and last three coefficients are zero for $u$ and 5.20 GHz for $f_q$, fixing the first two derivatives to zero at each endpoint.
\onecolumngrid
\vspace{6pt}
\noindent\begin{minipage}{\textwidth}
\makeatletter
\def\@captype{table}
\makeatother
\small
\caption{Interior spline coefficients for the direct and filtered readout controls.}\label{tab:coeffs}
\begin{ruledtabular}
\begin{tabular}{ccccc}
Index & \multicolumn{2}{c}{Direct} & \multicolumn{2}{c}{Filtered} \\
 & $u$ & $f_q$ (GHz) & $u$ & $f_q$ (GHz) \\
\input{coefficients.tex}
\end{tabular}
\end{ruledtabular}
\end{minipage}\par
\vspace{6pt}
\twocolumngrid

\renewcommand{\bibfont}{\small\linespread{0.95}\selectfont\emergencystretch=1em}
\bibliographystyle{apsrev4-2-linked}
\bibliography{references}
\end{document}

%% file: coefficients.tex
4 & 0.304000000000 & 5.170574106018 & 0.020167973404 & 5.203815177719 \\
5 & 0.762048517911 & 5.128244710852 & 0.516167973404 & 5.204900442994 \\
6 & 0.930087131565 & 5.201035367122 & 0.468035007194 & 4.998691613318 \\
7 & 0.859787001695 & 5.214098615191 & 0.516731446501 & 5.011299864892 \\
8 & 0.669827379534 & 5.126442895298 & 0.339346532768 & 5.177187400183 \\
9 & 0.303980263082 & 5.145895230784 & 0.000803376724 & 5.212838959612 \\

%% file: references.bib
@article{geerlings,
  author = {K. Geerlings and Z. Leghtas and I. M. Pop and S. Shankar and L. Frunzio and R. J. Schoelkopf and M. Mirrahimi and M. H. Devoret},
  title = {Demonstrating a Driven Reset Protocol for a Superconducting Qubit},
  journal = {Phys. Rev. Lett.},
  volume = {110},
  pages = {120501},
  year = {2013},
  doi = {10.1103/PhysRevLett.110.120501}
}

@article{magnard,
  author = {P. Magnard and P. Kurpiers and B. Royer and T. Walter and J.-C. Besse and S. Gasparinetti and M. Pechal and J. Heinsoo and S. Storz and A. Blais and A. Wallraff},
  title = {Fast and Unconditional All-Microwave Reset of a Superconducting Qubit},
  journal = {Phys. Rev. Lett.},
  volume = {121},
  pages = {060502},
  year = {2018},
  doi = {10.1103/PhysRevLett.121.060502}
}

@article{mcEwen,
  author = {M. McEwen and D. Kafri and Z. Chen and others},
  title = {Removing leakage-induced correlated errors in superconducting quantum error correction},
  journal = {Nat. Commun.},
  volume = {12},
  pages = {1761},
  year = {2021},
  doi = {10.1038/s41467-021-21982-y}
}

@article{basilewitsch,
  author = {D. Basilewitsch and J. Fischer and D. M. Reich and D. Sugny and C. P. Koch},
  title = {Fundamental Bounds on Qubit Reset},
  journal = {Phys. Rev. Research},
  volume = {3},
  pages = {013110},
  year = {2021},
  doi = {10.1103/PhysRevResearch.3.013110}
}

@book{watrous,
  author = {J. Watrous},
  title = {The Theory of Quantum Information},
  publisher = {Cambridge University Press},
  address = {Cambridge},
  year = {2018},
  doi = {10.1017/9781316848142}
}

@article{kretschmann,
  author = {D. Kretschmann and D. Schlingemann and R. F. Werner},
  title = {A Continuity Theorem for {Stinespring}'s Dilation},
  journal = {J. Funct. Anal.},
  volume = {255},
  pages = {1889--1904},
  year = {2008},
  doi = {10.1016/j.jfa.2008.07.023}
}

@article{leggett,
  author = {A. J. Leggett and S. Chakravarty and A. T. Dorsey and M. P. A. Fisher and A. Garg and W. Zwerger},
  title = {Dynamics of the dissipative two-state system},
  journal = {Rev. Mod. Phys.},
  volume = {59},
  pages = {1--85},
  year = {1987},
  doi = {10.1103/RevModPhys.59.1}
}

@misc{ortegareset,
  author = {C. Ortega-Taberner and E. O'Neill and P. R. Eastham},
  title = {Qubit reset beyond the {Born-Markov} approximation: Optimal driving to overcome polaron formation},
  year = {2026},
  eprint = {2603.09914},
  archiveprefix = {arXiv},
  primaryclass = {quant-ph}
}

@misc{ortegaenv,
  author = {C. Ortega-Taberner and E. O'Neill and P. R. Eastham},
  title = {Quantum control of the environment in open quantum systems enables rapid qubit reset},
  year = {2026},
  eprint = {2603.09913},
  archiveprefix = {arXiv},
  primaryclass = {quant-ph}
}

@article{chiribella,
  author = {G. Chiribella and G. M. D'Ariano and P. Perinotti},
  title = {Theoretical framework for quantum networks},
  journal = {Phys. Rev. A},
  volume = {80},
  pages = {022339},
  year = {2009},
  doi = {10.1103/PhysRevA.80.022339}
}

@article{pollock,
  author = {F. A. Pollock and C. Rodr\'{i}guez-Rosario and T. Frauenheim and M. Paternostro and K. Modi},
  title = {Non-{Markovian} quantum processes: Complete framework and efficient characterization},
  journal = {Phys. Rev. A},
  volume = {97},
  pages = {012127},
  year = {2018},
  doi = {10.1103/PhysRevA.97.012127}
}

@article{pollockmarkov,
  author = {F. A. Pollock and C. Rodr\'{i}guez-Rosario and T. Frauenheim and M. Paternostro and K. Modi},
  title = {Operational {Markov} Condition for Quantum Processes},
  journal = {Phys. Rev. Lett.},
  volume = {120},
  pages = {040405},
  year = {2018},
  doi = {10.1103/PhysRevLett.120.040405}
}

@article{milz,
  author = {S. Milz and K. Modi},
  title = {Quantum Stochastic Processes and Quantum non-{Markovian} Phenomena},
  journal = {PRX Quantum},
  volume = {2},
  pages = {030201},
  year = {2021},
  doi = {10.1103/PRXQuantum.2.030201}
}

@article{white,
  author = {G. A. L. White and C. D. Hill and F. A. Pollock and L. C. L. Hollenberg and K. Modi},
  title = {Demonstration of non-{Markovian} process characterisation and control on a quantum processor},
  journal = {Nat. Commun.},
  volume = {11},
  pages = {6301},
  year = {2020},
  doi = {10.1038/s41467-020-20113-3}
}

@misc{wassner,
  author = {C. Wassner and J. Fuksa and J. Eisert and G. A. L. White},
  title = {Formalising an operational continuum limit of quantum combs},
  year = {2026},
  eprint = {2601.16974v3},
  archiveprefix = {arXiv},
  primaryclass = {quant-ph}
}

@misc{fuksa,
  author = {J. Fuksa and C. Wassner and J. Eisert and G. A. L. White},
  title = {Dilation theorem for continuum quantum stochastic processes},
  year = {2026},
  eprint = {2609.35403},
  archiveprefix = {arXiv},
  primaryclass = {quant-ph}
}

@article{feynman,
  author = {R. P. Feynman and Vernon, Jr., F. L.},
  title = {The theory of a general quantum system interacting with a linear dissipative system},
  journal = {Ann. Phys.},
  volume = {24},
  pages = {118--173},
  year = {1963},
  doi = {10.1016/0003-4916(63)90068-X}
}

@article{makri1,
  author = {N. Makri and D. E. Makarov},
  title = {Tensor propagator for iterative quantum time evolution of reduced density matrices. I. Theory},
  journal = {J. Chem. Phys.},
  volume = {102},
  pages = {4600--4610},
  year = {1995},
  doi = {10.1063/1.469508}
}

@article{koch,
  author = {J. Koch and T. M. Yu and J. Gambetta and A. A. Houck and D. I. Schuster and J. Majer and A. Blais and M. H. Devoret and S. M. Girvin and R. J. Schoelkopf},
  title = {Charge-insensitive qubit design derived from the {Cooper} pair box},
  journal = {Phys. Rev. A},
  volume = {76},
  pages = {042319},
  year = {2007},
  doi = {10.1103/PhysRevA.76.042319}
}

@article{nigg,
  author = {S. E. Nigg and H. Paik and B. Vlastakis and G. Kirchmair and S. Shankar and L. Frunzio and M. H. Devoret and R. J. Schoelkopf and S. M. Girvin},
  title = {Black-Box Superconducting Circuit Quantization},
  journal = {Phys. Rev. Lett.},
  volume = {108},
  pages = {240502},
  year = {2012},
  doi = {10.1103/PhysRevLett.108.240502}
}

@article{reed,
  author = {M. D. Reed and B. R. Johnson and A. A. Houck and L. DiCarlo and J. M. Chow and D. I. Schuster and L. Frunzio and R. J. Schoelkopf},
  title = {Fast reset and suppressing spontaneous emission of a superconducting qubit},
  journal = {Appl. Phys. Lett.},
  volume = {96},
  pages = {203110},
  year = {2010},
  doi = {10.1063/1.3435463}
}

@article{jeffrey,
  author = {E. Jeffrey and D. Sank and J. Y. Mutus and others},
  title = {Fast Accurate State Measurement with Superconducting Qubits},
  journal = {Phys. Rev. Lett.},
  volume = {112},
  pages = {190504},
  year = {2014},
  doi = {10.1103/PhysRevLett.112.190504}
}

@article{sete,
  author = {E. A. Sete and J. M. Martinis and A. N. Korotkov},
  title = {Quantum theory of a bandpass {Purcell} filter for qubit readout},
  journal = {Phys. Rev. A},
  volume = {92},
  pages = {012325},
  year = {2015},
  doi = {10.1103/PhysRevA.92.012325}
}

@article{heinsoo,
  author = {J. Heinsoo and C. K. Andersen and A. Remm and S. Krinner and T. Walter and Y. Salath\'{e} and S. Gasparinetti and J.-C. Besse and A. Poto\v{c}nik and A. Wallraff and C. Eichler},
  title = {Rapid High-fidelity Multiplexed Readout of Superconducting Qubits},
  journal = {Phys. Rev. Applied},
  volume = {10},
  pages = {034040},
  year = {2018},
  doi = {10.1103/PhysRevApplied.10.034040}
}

@article{khaneja,
  author = {N. Khaneja and T. Reiss and C. Kehlet and T. Schulte-Herbr\"uggen and S. J. Glaser},
  title = {Optimal control of coupled spin dynamics: Design of {NMR} pulse sequences by gradient ascent algorithms},
  journal = {J. Magn. Reson.},
  volume = {172},
  pages = {296--305},
  year = {2005},
  doi = {10.1016/j.jmr.2004.11.004}
}

@article{fux,
  author = {G. E. Fux and E. P. Butler and P. R. Eastham and B. W. Lovett and J. Keeling},
  title = {Efficient Exploration of Hamiltonian Parameter Space for Optimal Control of Non-{Markovian} Open Quantum Systems},
  journal = {Phys. Rev. Lett.},
  volume = {126},
  pages = {200401},
  year = {2021},
  doi = {10.1103/PhysRevLett.126.200401}
}

@article{zhu,
  author = {C. Zhu and R. H. Byrd and P. Lu and J. Nocedal},
  title = {Algorithm 778: {L-BFGS-B}},
  journal = {ACM Trans. Math. Softw.},
  volume = {23},
  pages = {550--560},
  year = {1997},
  doi = {10.1145/279232.279236}
}

@article{tanimura89,
  author = {Y. Tanimura and R. Kubo},
  title = {Time Evolution of a Quantum System in Contact with a Nearly {Gaussian-Markoffian} Noise Bath},
  journal = {J. Phys. Soc. Jpn.},
  volume = {58},
  pages = {101--114},
  year = {1989},
  doi = {10.1143/JPSJ.58.101}
}

@article{tanimura20,
  author = {Y. Tanimura},
  title = {Numerically ``exact'' approach to open quantum dynamics: The hierarchical equations of motion ({HEOM})},
  journal = {J. Chem. Phys.},
  volume = {153},
  pages = {020901},
  year = {2020},
  doi = {10.1063/5.0011599}
}

@article{ikeda,
  author = {T. Ikeda and G. D. Scholes},
  title = {Generalization of the hierarchical equations of motion theory for efficient calculations with arbitrary correlation functions},
  journal = {J. Chem. Phys.},
  volume = {152},
  pages = {204101},
  year = {2020},
  doi = {10.1063/5.0007327}
}

@article{mascherpa,
  author = {F. Mascherpa and A. Smirne and S. F. Huelga and M. B. Plenio},
  title = {Open Systems with Error Bounds: {Spin-Boson} Model with Spectral Density Variations},
  journal = {Phys. Rev. Lett.},
  volume = {118},
  pages = {100401},
  year = {2017},
  doi = {10.1103/PhysRevLett.118.100401}
}

@article{woods,
  author = {M. P. Woods and M. Cramer and M. B. Plenio},
  title = {Simulating Bosonic Baths with Error Bars},
  journal = {Phys. Rev. Lett.},
  volume = {115},
  pages = {130401},
  year = {2015},
  doi = {10.1103/PhysRevLett.115.130401}
}

@article{vadimov,
  author = {V. Vadimov},
  title = {On truncations of hierarchical equations of motion for finite-dimensional systems},
  journal = {SciPost Phys. Core},
  volume = {9},
  pages = {062},
  year = {2026},
  doi = {10.21468/SciPostPhysCore.9.3.062}
}

@article{anandan,
  author = {J. Anandan and Y. Aharonov},
  title = {Geometry of quantum evolution},
  journal = {Phys. Rev. Lett.},
  volume = {65},
  pages = {1697--1700},
  year = {1990},
  doi = {10.1103/PhysRevLett.65.1697}
}

@article{deffner,
  author = {S. Deffner and E. Lutz},
  title = {Quantum Speed Limit for Non-{Markovian} Dynamics},
  journal = {Phys. Rev. Lett.},
  volume = {111},
  pages = {010402},
  year = {2013},
  doi = {10.1103/PhysRevLett.111.010402}
}

@article{landauer,
  author = {R. Landauer},
  title = {Irreversibility and Heat Generation in the Computing Process},
  journal = {IBM J. Res. Dev.},
  volume = {5},
  pages = {183--191},
  year = {1961},
  doi = {10.1147/rd.53.0183}
}

@article{reeb,
  author = {D. Reeb and M. M. Wolf},
  title = {An improved {Landauer} principle with finite-size corrections},
  journal = {New J. Phys.},
  volume = {16},
  pages = {103011},
  year = {2014},
  doi = {10.1088/1367-2630/16/10/103011}
}

@article{perarnau,
  author = {M. Perarnau-Llobet and H. Wilming and A. Riera and R. Gallego and J. Eisert},
  title = {Strong Coupling Corrections in Quantum Thermodynamics},
  journal = {Phys. Rev. Lett.},
  volume = {120},
  pages = {120602},
  year = {2018},
  doi = {10.1103/PhysRevLett.120.120602}
}

@article{rolandi,
  author = {A. Rolandi and M. Perarnau-Llobet},
  title = {Finite-time {Landauer} principle beyond weak coupling},
  journal = {Quantum},
  volume = {7},
  pages = {1161},
  year = {2023},
  doi = {10.22331/q-2023-11-03-1161}
}

@article{taranto,
  author = {P. Taranto and F. Bakhshinezhad and A. Bluhm and R. Silva and N. Friis and M. P. E. Lock and G. Vitagliano and F. C. Binder and T. Debarba and E. Schwarzhans and F. Clivaz and M. Huber},
  title = {Landauer Versus {Nernst}: What is the True Cost of Cooling a Quantum System?},
  journal = {PRX Quantum},
  volume = {4},
  pages = {010332},
  year = {2023},
  doi = {10.1103/PRXQuantum.4.010332}
}

@article{vu,
  author = {Van Vu, T. and K. Saito},
  title = {Finite-Time Quantum {Landauer} Principle and Quantum Coherence},
  journal = {Phys. Rev. Lett.},
  volume = {128},
  pages = {010602},
  year = {2022},
  doi = {10.1103/PhysRevLett.128.010602}
}

@article{araki,
  author = {H. Araki and E. J. Woods},
  title = {Representations of the canonical commutation relations describing a nonrelativistic infinite free {Bose} gas},
  journal = {J. Math. Phys.},
  volume = {4},
  pages = {637--662},
  year = {1963},
  doi = {10.1063/1.1704002}
}

@article{tamascelli19,
  author = {D. Tamascelli and A. Smirne and J. Lim and S. F. Huelga and M. B. Plenio},
  title = {Efficient Simulation of Finite-Temperature Open Quantum Systems},
  journal = {Phys. Rev. Lett.},
  volume = {123},
  pages = {090402},
  year = {2019},
  doi = {10.1103/PhysRevLett.123.090402}
}

@article{shi,
  author = {Q. Shi and Y. Xu and Y. Yan and M. Xu},
  title = {Efficient propagation of the hierarchical equations of motion using the matrix product state method},
  journal = {J. Chem. Phys.},
  volume = {148},
  pages = {174102},
  year = {2018},
  doi = {10.1063/1.5026753}
}

@article{strathearn,
  author = {A. Strathearn and P. Kirton and D. Kilda and J. Keeling and B. W. Lovett},
  title = {Efficient non-{Markovian} quantum dynamics using time-evolving matrix product operators},
  journal = {Nat. Commun.},
  volume = {9},
  pages = {3322},
  year = {2018},
  doi = {10.1038/s41467-018-05617-3}
}

@article{jorgensen,
  author = {M. R. J{\o}rgensen and F. A. Pollock},
  title = {Exploiting the Causal Tensor Network Structure of Quantum Processes to Efficiently Simulate Non-{Markovian} Path Integrals},
  journal = {Phys. Rev. Lett.},
  volume = {123},
  pages = {240602},
  year = {2019},
  doi = {10.1103/PhysRevLett.123.240602}
}

@article{dunn,
  author = {I. S. Dunn and R. Tempelaar and D. R. Reichman},
  title = {Removing instabilities in the hierarchical equations of motion: Exact and approximate projection approaches},
  journal = {J. Chem. Phys.},
  volume = {150},
  pages = {184109},
  year = {2019},
  doi = {10.1063/1.5092616}
}

@article{krug,
  author = {M. Krug and J. Stockburger},
  title = {On stability issues of the {HEOM} method},
  journal = {Eur. Phys. J. Spec. Top.},
  volume = {232},
  pages = {3219--3226},
  year = {2023},
  doi = {10.1140/epjs/s11734-023-00972-9}
}

@article{chin,
  author = {A. W. Chin and A. Rivas and S. F. Huelga and M. B. Plenio},
  title = {Exact mapping between system-reservoir quantum models and semi-infinite discrete chains using orthogonal polynomials},
  journal = {J. Math. Phys.},
  volume = {51},
  pages = {092109},
  year = {2010},
  doi = {10.1063/1.3490188}
}

@article{tamascelli18,
  author = {D. Tamascelli and A. Smirne and S. F. Huelga and M. B. Plenio},
  title = {Nonperturbative Treatment of non-{Markovian} Dynamics of Open Quantum Systems},
  journal = {Phys. Rev. Lett.},
  volume = {120},
  pages = {030402},
  year = {2018},
  doi = {10.1103/PhysRevLett.120.030402}
}

@article{dicke,
  author = {R. H. Dicke},
  title = {Coherence in Spontaneous Radiation Processes},
  journal = {Phys. Rev.},
  volume = {93},
  pages = {99--110},
  year = {1954},
  doi = {10.1103/PhysRev.93.99}
}

@article{zanardi,
  author = {P. Zanardi and M. Rasetti},
  title = {Noiseless Quantum Codes},
  journal = {Phys. Rev. Lett.},
  volume = {79},
  pages = {3306--3309},
  year = {1997},
  doi = {10.1103/PhysRevLett.79.3306}
}

@article{lidar,
  author = {D. A. Lidar and I. L. Chuang and K. B. Whaley},
  title = {Decoherence-Free Subspaces for Quantum Computation},
  journal = {Phys. Rev. Lett.},
  volume = {81},
  pages = {2594--2597},
  year = {1998},
  doi = {10.1103/PhysRevLett.81.2594}
}

@article{kubo,
  author = {R. Kubo},
  title = {The fluctuation-dissipation theorem},
  journal = {Rep. Prog. Phys.},
  volume = {29},
  pages = {255--284},
  year = {1966},
  doi = {10.1088/0034-4885/29/1/306}
}

@article{xiao2026,
  author = {Xiao, Y.-X. and Feng, D. and Gu, X.-Y. and Liang, G.-H. and Wang, M.-C. and Peng, Z.-Y. and Chen, B.-J. and Yan, Y. and Mei, Z.-Y. and Zhao, S.-L. and Bu, Y.-Z. and Deng, C.-L. and Yang, K. and Tian, Y. and Song, X. and Zheng, D. and Zhang, Y.-X. and Shi, Y.-H. and Xiang, Z. and Xu, K. and Fan, H.},
  title = {Flexible Readout and Unconditional Reset for Superconducting Multiqubit Processors with Tunable {Purcell} Filters},
  journal = {Phys. Rev. Lett.},
  volume = {136},
  pages = {070601},
  year = {2026},
  doi = {10.1103/vwrv-x1kr}
}

@article{gu2026,
  author = {Gu, X.-Y. and Feng, D. and Peng, Z.-Y. and Liang, G.-H. and He, Y. and Xiao, Y. and Wang, M.-C. and Yan, Y. and Chen, B.-J. and Mei, Z.-Y. and Bu, Y.-Z. and Zhang, J.-C. and Song, J.-C. and Deng, C.-L. and Shi, Y.-H. and Song, X. and Zheng, D. and Xu, K. and Xiang, Z. and Fan, H.},
  title = {Multimode {Purcell} filter for superconducting-qubit reset and readout with intrinsic {Purcell} protection},
  journal = {Phys. Rev. Applied},
  volume = {25},
  pages = {044003},
  year = {2026},
  doi = {10.1103/k398-k98j}
}

@article{wideband2025,
  author = {Kim, G. and Butler, A. and Ferreira, V. S. and Zhang, X. and Hadley, A. and Kim, E. and Painter, O.},
  title = {Fast unconditional reset and leakage reduction of a tunable superconducting qubit via an engineered dissipative bath},
  journal = {Phys. Rev. Applied},
  volume = {24},
  pages = {014013},
  year = {2025},
  doi = {10.1103/6wc6-78y3}
}

@article{fixed2026,
  author = {Chen, L. and Fors, S. P. and Yan, Z. and Ali, A. and Abad, T. and Huang, T. and Osman, A. and Moschandreou, E. and Lienhard, B. and Kosen, S. and Li, H.-X. and Shiri, D. and Liu, T. and Hill, S. and Amin, A.-A. and Rehammar, R. and Dahiya, M. and Nylander, A. and Rommel, M. and Roudsari, A. F. and Caputo, M. and Gr{\"{o}}nberg, L. and Govenius, J. and Dobsicek, M. and Giannelli, M. F. and Kockum, A. F. and Bylander, J. and Tancredi, G.},
  title = {Fast, unconditional reset and leakage reduction in fixed-frequency transmon qubits},
  journal = {npj Quantum Inf.},
  volume = {12},
  pages = {135},
  year = {2026},
  doi = {10.1038/s41534-026-01356-2}
}

@article{mispin2018,
  author = {Mi, X. and Benito, M. and Putz, S. and Zajac, D. M. and Taylor, J. M. and Burkard, Guido and Petta, J. R.},
  title = {A coherent spin--photon interface in silicon},
  journal = {Nature},
  volume = {555},
  pages = {599--603},
  year = {2018},
  doi = {10.1038/nature25769}
}

@article{riedel2017,
  author = {Riedel, Daniel and S{\"o}llner, Immo and Shields, Brendan J. and Starosielec, Sebastian and Appel, Patrick and Neu, Elke and Maletinsky, Patrick and Warburton, Richard J.},
  title = {Deterministic Enhancement of Coherent Photon Generation from a Nitrogen-Vacancy Center in Ultrapure Diamond},
  journal = {Phys. Rev. X},
  volume = {7},
  pages = {031040},
  year = {2017},
  doi = {10.1103/PhysRevX.7.031040}
}
